\documentclass[a4paper,11pt]{article}
\usepackage[left=1.7cm,right=1.7cm,top=1.8cm,bottom=1.8cm]{geometry}
\usepackage[utf8]{inputenc}
\usepackage[T1]{fontenc}
\usepackage{lmodern}
\usepackage{graphicx}
\graphicspath{{./}{./figures/}{./tables/}}
\usepackage{booktabs}
\usepackage{longtable}
\usepackage{amsmath,amssymb}
\usepackage{slashed}
\usepackage{hyperref}
\usepackage{cite}
\usepackage{xcolor}
\allowdisplaybreaks
\usepackage{microtype}
\usepackage{tabularx}
\usepackage{float}
\title{Mass of the Isoscalar $\Xi_b'\bar D$ Pentaquark Candidate from QCD Sum Rules with Machine Learning Assisted Analysis}
\author{%
Tarik Akan$^{1}$%
\thanks{%
\href{mailto:tarik.akan@bozok.edu.tr}
{tarik.akan@bozok.edu.tr} (Corresponding author)}, M. Ali Olpak$^{2}$ \thanks{\href{mailto:maolpak@thk.edu.tr}
{maolpak@thk.edu.tr}}
\\[2mm]
$^{1}$Department of Physics, Yozgat Bozok University,\\
Yozgat, T\"urkiye\\[1mm]
$^{2}$Department of Electrical and Electronics Engineering,\\
University of Turkish Aeronautical Association,\\
Ankara, T\"urkiye
}
\date{}

\begin{document}
\maketitle

\begin{abstract}
We study the isoscalar $\Xi_b^{\prime}\bar{D}$ pentaquark candidate with QCD sum rules and separate the negative parity state from the positive parity one. The Borel window and the continuum threshold are chosen by a fixed rule, which requires a sufficient pole contribution and a convergent operator product expansion. The mass obtained in this way is $7.717\pm0.065$~GeV, which lies slightly below the $\Xi_b^{\prime}\bar{D}$ threshold but agrees with it within 1.3 standard deviations. Because the mass rises with the continuum threshold and crosses the two hadron threshold while the same criteria are still satisfied, the sum rule does not decide at this order whether the channel binds. The uncertainties of the QCD inputs are propagated by Monte Carlo (MC) sampling, in which the window and the continuum threshold are selected again for every sample, and the resulting mass, $7.727\pm0.079$~GeV, agrees with the direct analysis. A Machine Learning (ML) emulator, which uses histogram based gradient boosting and is trained on the MC samples, reduces the computation time and the statistical error. The MC and ML stages are first tested on the $\rho$ meson and nucleon sum rules, where they give masses close to the published MC values.
\end{abstract}

\section{Introduction}
\begin{sloppypar}

Quantum chromodynamics allows color singlet hadrons beyond the minimal quark model configurations, and over the last two decades many multiquark candidates have appeared in the charmonium and bottomonium mass regions. The review of Ref.~\cite{chen2016} summarizes their experimental status and the main structural interpretations, among which the hadronic molecular picture relates multiquark candidates to hadronic thresholds, coupled channels and heavy quark symmetry~\cite{Guo2018}. Although proximity to a two hadron threshold can support a molecular interpretation, it does not establish the internal structure of a state. An independent analysis based on QCD sum rules is therefore useful.

Five flavor systems extend this program to open flavor. The $\Xi_b'\bar D$ configuration, whose quark content is $b\bar c s u d$, contains five distinct flavors. Related $\Xi_b^{(\prime,*)}\bar D^{(*)}$ and $\Xi_c^{(\prime,*)}B^{(*)}$ systems have been studied in hadronic molecular models~\cite{WangLiu2026}, and pentaquarks with open charm and bottom have also been examined with symmetry based and related approaches~\cite{Peng2022,Lin2024}. The results of these studies depend on the interaction kernel, the symmetry based couplings and the regulator choices~\cite{WangLiu2026,Lin2024,Peng2022}. None of them, however, treats the $\Xi_b'\bar D$ channel with QCD sum rules, as we do here within the standard SVZ framework~\cite{SVZ1,SVZ2,reinders1985}.

QCD sum rules have also been applied to hidden charm pentaquark channels. In particular, earlier analyses of molecular five quark currents and of explicit isospin eigenstates show that the extracted masses are sensitive to the current choice and to the QCD inputs~\cite{WangXin2021,WangWang2022}, and the choice of heavy baryon currents is discussed in Ref.~\cite{WangHuang2003}. In this work we study the isoscalar $\Xi_b'\bar D$ current through dimension five in the operator product expansion. The extracted mass depends on both the Borel parameter and the continuum threshold, whose admissible ranges are not known in advance in a channel with two heavy quarks and a truncated operator product expansion. The main aim of this work is therefore to find out how far the usual criteria determine these ranges, and with them the mass. The Borel window is constructed by requiring that the operator product expansion converges and that the pole contribution is sufficient~\cite{reinders1985}. The continuum threshold then follows from the threshold scan, after which the negative parity mass and residue are extracted within the resulting windows. We also examine how the results depend on the QCD inputs, and we compare the extracted mass with the physical $\Xi_b'\bar D$ threshold~\cite{PDG2026}.

MC uncertainty propagation was introduced in QCD sum rules as a way to sample uncertain QCD inputs and to obtain distributions for the extracted hadronic parameters~\cite{Leinweber1997}. Following this approach, our numerical analysis first repeats the complete sum rule calculation over sampled QCD inputs. An ML emulator based on gradient boosted decision trees~\cite{Friedman2001}, which is trained and validated on this direct sample, then extends it to global sensitivity and multi fidelity uncertainty studies. Since no experimental mass is available for the $\Xi_b'\bar D$ channel, we first apply the sampling and emulation steps to the $\rho$ meson and nucleon sum rules of Ref.~\cite{Leinweber1997}, where both the published MC distributions and the measured masses can be compared with our output.

The QCD Sum Rules Methodology section defines the current, the parity projection, the operator product expansion and the numerical criteria, and it tests the MC and ML procedure on the sum rules of Ref.~\cite{Leinweber1997}. The Results and Discussion section first fixes the Borel window and the continuum threshold and evaluates the uncertainties, including the direct MC, then presents the resulting mass and residue, and finally turns to the ML analysis. The Conclusion is followed by an Appendix, which gives the benchmark sum rules and the analytic spectral densities used in the calculation.

\end{sloppypar}
\section{QCD Sum Rules Methodology}

  We analyze the isoscalar $\Xi_b^{\prime}\bar D$ channel within the two point QCD sum rule framework~\cite{SVZ1,SVZ2,reinders1985}.

\subsection{Interpolating current and the two point correlation function}

An $S$ wave $\Xi_b^{\prime}\bar{D}$ configuration couples a spin one half sextet bottom baryon to a pseudoscalar charmed meson, so that the total spin is one half and the intrinsic parity is negative. We therefore use a local baryon meson product current, whose bottom baryon block is written as
\begin{equation}\eta^{q}(x)=\varepsilon^{abc}\left[q^{aT}(x)\,C\gamma_{\mu}\,s^{b}(x)\right]\gamma^{\mu}\gamma_{5}\,b^{c}(x),\end{equation}
 where $q=u,d$ and the axial vector $qs$ diquark selects the flavor sextet $\Xi_b^{\prime}$ current. Because the classification of heavy baryon currents and the consequences of this diquark assignment are analyzed in Refs.~\cite{WangHuang2003,Aliev2010}, we adopt their sextet structure without modification. The charmed meson block reads
\begin{equation}\chi^{q}(x)=\bar{c}^{\,e}(x)\,i\gamma_{5}\,q^{e}(x),\end{equation}
 where the pseudoscalar bilinear interpolates the $\bar D$ meson.

The isoscalar current is the combination
\begin{equation}
J(x)=\frac{1}{\sqrt{2}}\left[\eta^{u}(x)\,\chi^{d}(x)-\eta^{d}(x)\,\chi^{u}(x)\right],
\end{equation}
 where the relative sign selects $I=0$~\cite{WangWang2022}. The first term corresponds to the $\Xi_b^{\prime 0}D^{-}$ configuration and the second to the $\Xi_b^{\prime -}\bar{D}^{0}$ configuration, so that in both terms the quark content is $b\bar c s u d$.

We analyze the two point correlation function
\begin{equation}
\Pi(q)=i\int d^{4}x\,e^{iq\cdot x}\,\langle 0|\mathcal{T}\{J(x)\bar{J}(0)\}|0\rangle,
\end{equation}
 where $q$ is the external momentum and $\bar J=J^\dagger\gamma_0$. The correlator is decomposed as
\begin{equation}
\Pi(q)=\slashed{q}\,\Pi_{1}(q^{2})+\Pi_{0}(q^{2}),
\end{equation}
 where $\Pi_1$ and $\Pi_0$ multiply the $\slashed q$ and unit Dirac structures, respectively.

Since the current couples to both parities, the hadronic matrix elements are
\begin{equation}
\langle 0|J|B^{-}(q)\rangle=\lambda_{-}\,u(q),\qquad
\langle 0|J|B^{+}(q)\rangle=\lambda_{+}\,i\gamma_{5}\,u(q),
\end{equation}
where $B^{\mp}$ denote the lowest negative and positive parity states in the channel, $u(q)$ is a Dirac spinor and $\lambda_{\mp}$ are the residues. With this current convention, the coupling without $\gamma_5$ selects the negative parity pole. Isolating the ground state contributions then gives
\begin{equation}
\Pi^{\rm phen}(q)=\lambda_{-}^{2}\,\frac{\slashed{q}+M_{-}}{M_{-}^{2}-q^{2}}
+\lambda_{+}^{2}\,\frac{\slashed{q}-M_{+}}{M_{+}^{2}-q^{2}}+\cdots,
\end{equation}
where $M_{\mp}$ are the masses of the two lowest states and the ellipsis stands for higher excitations and the continuum. Because the two poles enter the scalar structure with opposite signs, the parity projected spectral densities are
\begin{equation}
\rho^{\mp}(s)=\sqrt{s}\,\rho_{1}(s)\pm\rho_{0}(s),
\end{equation}
where $\rho_{1}(s)=\frac{1}{\pi}{\rm Im}\,\Pi_{1}(s)$ and $\rho_{0}(s)=\frac{1}{\pi}{\rm Im}\,\Pi_{0}(s)$ are the spectral densities of the two invariant amplitudes. The upper sign defines the negative parity projection and the lower sign the positive parity projection. The main results of this work are obtained from $\rho^{-}$, whereas $\rho^{+}$ is retained as a control channel.

The invariants obey the dispersion relation
\begin{equation}
\Pi_{i}(q^{2})=\int_{s_{\min}}^{\infty}ds\,\frac{\rho_{i}(s)}{s-q^{2}}+\text{subtractions},
\end{equation}
where $i=0,1$ and the subtraction polynomial is removed by the Borel transform. The lower OPE integration limit is
\begin{equation}
s_{\min}={(m_{b}+m_{c})}^{2},
\end{equation}
where $m_b$ and $m_c$ are the heavy quark masses. The quark masses and the condensates are used directly at the values listed in Table~\ref{tab:inputs}, without evolving them to a common renormalization scale. The Wilson coefficients are taken at leading order in $\alpha_s$, so that $\alpha_s$ does not appear separately in the sum rule. The strange mass is kept to linear order in the numerators, and $m_s^2$ is retained in the denominator of the strange propagator. The second point matters at dimension four, where a gluon attached to the strange line doubles its propagator. With a massless denominator the terms proportional to $m_cm_s$ behave as $\int d\epsilon/\epsilon$ for $\epsilon=1-x_s\to0$, where $x_s$ is the parameter of the strange line, and the integral diverges logarithmically, whereas $m_s^2$ cuts it off at $\epsilon\sim m_s^2/s$. The terms that contain a strange propagator therefore start at $(m_b+m_c+m_s)^2$, while $s_{\min}$ is set by the terms in which the strange line is replaced by a condensate.

\begin{table}[htbp]
\centering
\caption{QCD inputs and their one standard deviation ranges, used both in the one at a time variations and as Gaussian distributions in the MC. The arguments of $m_b$, $m_c$, $m_s$, $\langle\bar qq\rangle$ and $m_0^2$ are the scales at which the values are quoted.}
\label{tab:inputs}
\begin{tabular}{lc}
\toprule
Input & Value \\
\midrule
$m_b(m_b)$ & $4.18\pm0.03$ GeV \\
$m_c(m_c)$ & $1.275\pm0.025$ GeV \\
$m_s(2~{\rm GeV})$ & $0.095\pm0.005$ GeV \\
$\langle\bar qq\rangle(1~{\rm GeV})$ & $-(0.240\pm0.010)^3$ GeV$^3$ \\
$\langle\bar ss\rangle/\langle\bar qq\rangle$ & $0.80\pm0.05$ \\
$m_0^2(1~{\rm GeV})$ & $0.80\pm0.10$ GeV$^2$ \\
$\langle g_s^2G^2\rangle=4\pi^2\langle\tfrac{\alpha_s}{\pi}G^2\rangle$ & $4\pi^2(0.012\pm0.004)$ GeV$^4$ \\
\bottomrule
\end{tabular}
\end{table}

\subsection{Operator product expansion, Borel window and working criteria}

The OPE uses the standard light and heavy quark propagators, and the light quark propagator in coordinate space reads
\begin{align}
S_{q}^{ab}(x)=&\;\frac{i\,\delta^{ab}\slashed{x}}{2\pi^{2}x^{4}}
-\frac{\delta^{ab}m_{q}}{4\pi^{2}x^{2}}
-\frac{\delta^{ab}\langle\bar{q}q\rangle}{12}
+\frac{i\,\delta^{ab}\slashed{x}\,m_{q}\langle\bar{q}q\rangle}{48}\nonumber\\
&-\frac{\delta^{ab}x^{2}\langle\bar{q}g_{s}\sigma Gq\rangle}{192}
+\frac{i\,\delta^{ab}x^{2}\slashed{x}\,m_{q}\langle\bar{q}g_{s}\sigma Gq\rangle}{1152}\nonumber\\
&-\frac{i\,g_{s}G^{\alpha\beta\,ab}}{32\pi^{2}x^{2}}
\left(\slashed{x}\sigma_{\alpha\beta}+\sigma_{\alpha\beta}\slashed{x}\right)+\cdots,
\end{align}
 in standard condensate notation. The same expression with $q\to s$ and with $m_{s}$ retained supplies the strange propagator, so that the strange condensates $\langle\bar{s}s\rangle$ and $\langle\bar{s}g_{s}\sigma Gs\rangle$ enter separately. The heavy quark propagator, in contrast, is taken in momentum space,
\begin{equation}
S_{Q}^{ab}(p)=\frac{\delta^{ab}}{\slashed{p}-m_{Q}}
-\frac{g_{s}G^{\alpha\beta\,ab}}{4}\,
\frac{\sigma_{\alpha\beta}(\slashed{p}+m_{Q})+(\slashed{p}+m_{Q})\sigma_{\alpha\beta}}
{{(p^{2}-m_{Q}^{2})}^{2}}+\cdots,
\end{equation}
 where $Q=b,c$ and the coordinate space propagator is $S_Q(x)=i\int\frac{d^4p}{(2\pi)^4}\,e^{-ip\cdot x}S_Q(p)$. When the quark fields of the strange line condense together with a gluon emitted from another line, the matrix element is needed to the same order in $m_s$ as the propagator above,
\begin{equation}
\langle s(x)\,\bar s(0)\,g_sG^{A}_{\alpha\beta}\rangle=-\frac{\langle\bar sg_s\sigma Gs\rangle}{192}\,t^{A}\Big[\sigma_{\alpha\beta}-\frac{i\,m_s}{4}\left(\slashed x\sigma_{\alpha\beta}+\sigma_{\alpha\beta}\slashed x\right)\Big]+\cdots,
\label{eq:mixed-ms}
\end{equation}
where $t^A$ are the color generators. The coefficient of the $m_s$ term follows from the equation of motion of the strange quark when operators with a derivative of the gluon field, which reduce to four quark operators of dimension six, are neglected. This term is of the same order as the $m_q\langle\bar qg_s\sigma Gq\rangle$ term of the light quark propagator, and both are retained.

We retain the perturbative term with $D=0$, the quark condensates with $D=3$, the gluon condensate $\langle g_{s}^{2}G^{2}\rangle$ with $D=4$ and the mixed condensates with $D=5$, where the OPE is truncated. The condensate conventions follow the standard QCD sum rule literature~\cite{reinders1985,SVZ1}, while the sensitivity to the numerical inputs is included in the uncertainty analysis. The part of the gluon condensate in which both gluons couple to the strange line is of the same order in $m_s$ but is not included, because it is infrared sensitive at linear order in $m_s$ and requires a separate treatment. The analytic spectral densities of all retained OPE sectors are listed in the Appendix.

Matching the two representations and invoking quark hadron duality above the continuum threshold removes the excited state contributions, so that after the Borel transform the negative parity sum rule reads
\begin{equation}
2M_{-}\lambda_{-}^{2}\,e^{-M_{-}^{2}/M_{B}^{2}}
=\int_{s_{\min}}^{s_{0}}ds\,\rho^{-}_{\rm OPE}(s)\,e^{-s/M_{B}^{2}}
\equiv\Pi^{-}(M_{B}^{2},s_{0}),
\end{equation}
where $s_0$ is the effective continuum threshold and $\rho^{-}_{\rm OPE}$ is the parity projected spectral density constructed from the truncated operator product expansion. The mass follows from the logarithmic derivative of the master relation with respect to the inverse Borel parameter,
\begin{equation}
M_{-}^{2}=\frac{\displaystyle\int_{s_{\min}}^{s_{0}}ds\,s\,\rho^{-}_{\rm OPE}(s)\,e^{-s/M_{B}^{2}}}
{\displaystyle\int_{s_{\min}}^{s_{0}}ds\,\rho^{-}_{\rm OPE}(s)\,e^{-s/M_{B}^{2}}}
=-\frac{\partial}{\partial(1/M_{B}^{2})}\ln\Pi^{-}(M_{B}^{2},s_{0}),
\end{equation}
where the residue $\lambda_{-}^{2}$ is obtained afterwards by substituting $M_{-}$ back into the master relation.

The working region is fixed by the pole contribution and by the convergence of the OPE. The pole contribution is evaluated from
\begin{equation}
{\rm PC}(M_{B}^{2},s_{0})=\frac{\Pi^{-}(M_{B}^{2},s_{0})}{\Pi^{-}(M_{B}^{2},\infty)},
\end{equation}
where the denominator contains the full OPE integral. Since PC decreases as $M_B^2$ grows, the PC condition fixes the upper Borel boundary. A criterion of $\mathrm{PC}\geq0.40$ is also used in multiquark QCD sum rule analyses such as Ref.~\cite{Zhang:2025qmg}. The fractional contribution of a fixed OPE sector is evaluated from
\begin{equation}
R_{D}(M_{B}^{2},s_{0})=\frac{\Pi^{-}_{D}(M_{B}^{2},s_{0})}{\Pi^{-}(M_{B}^{2},s_{0})},
\end{equation}
where $R_D$ is the signed dimension $D$ fraction and $\Pi^{-}_{D}$ is the contribution of the terms of dimension $D$ alone. The terms need not decrease strictly with their dimension~\cite{Bracco2012}, and we only require the higher dimension ones, $|R_4|$ and $|R_5|$, to be small, which fixes the lower boundary. The dimension three term is not limited, because the quark condensates are the leading nonperturbative contribution.

The continuum threshold is scanned once the admissible Borel window has been determined for each $s_0$. The adopted $\sqrt{s_0}$ is the lowest value that provides a Borel window of width $W\geq W_{\min}=0.5$ GeV$^2$ while satisfying $\mathrm{PC}\geq0.40$, $|R_4|\leq0.05$ and $|R_5|\leq0.05$, and $\sqrt{s_0}$ is also required to exceed the extracted mass. A smaller minimum width is not preferred, since the mass would then be examined over too short an interval to provide a meaningful test of the Borel stability, and the Borel uncertainty would be underestimated. Larger thresholds are not excluded by this rule, and the mass is therefore also reported as a function of $\sqrt{s_0}$. The edges of the window are the lowest and the highest scanned $M_B^2$ values that satisfy all criteria, and the central point is the scanned value at or just above their midpoint. The same rule is applied to the positive parity projection, with $M_+$ in place of $M_-$.

The QCD input contribution is evaluated by varying the quark masses, the condensates, and the mixed condensate parameter one at a time, after which the individual deviations are combined in quadrature,
\begin{equation}\delta_{\rm QCD}M_- = \left[\sum_k (\Delta_k M_-)^2\right]^{1/2},\end{equation}
where $\Delta_k M_-$ is the mass shift produced by varying the $k$th QCD input over its adopted range. The Borel window contribution is half the change of the mass across the window. For the continuum threshold we assign a range of $\pm0.1$ GeV. This range is chosen by hand and describes only the neighborhood of the selected point, while the wider dependence on the threshold and on the acceptance criteria is shown in Fig.~\ref{fig:fig09_mass_map} and Table~\ref{tab:criteria}. The simplex integrals are evaluated with a randomized quasi Monte Carlo rule that samples the region $\epsilon\to0$ uniformly in $\ln\epsilon$, and the numerical integration contribution is the standard deviation over five independent sequences. These grouped sources are then combined in quadrature to obtain the total uncertainty.

An MC uncertainty analysis for QCD sum rules, in which distributions of the QCD input parameters are propagated through the OPE to give distributions of the extracted hadronic quantities, was developed in Ref.~\cite{Leinweber1997}, and we follow the same idea here. Each direct MC sample is a complete QCD sum rule calculation for one sampled set of QCD inputs, in which the pole contribution and OPE convergence conditions are applied again, the Borel window is reselected, and the mass and residue are extracted from the accepted region. Since the selection rule is the same as for the central result, the width of the ensemble contains the changes of the window and of the threshold that the inputs induce.

With an exact tabulation of the spectral densities an ensemble of 1000 samples takes less than two minutes on a multicore computer, so the emulator described below is not needed for the MC result itself. It is useful where many more evaluations are required, namely for ensembles of $10^5$ samples and for global sensitivity designs, and as a control variate.

\subsection[ML assisted uncertainty propagation and its benchmark]{ML assisted uncertainty propagation and its benchmark on the $\rho$ meson and nucleon}
\label{sec:benchmark}

The ML stage starts from the MC calculation described above. An emulator is trained on the resulting evaluations and tested on held out samples before it is used for larger ensembles, while the QCD input ranges and the acceptance conditions are kept unchanged. The trained emulator approximates the numerical map from the QCD inputs to the output of the full sum rule analysis.

The ML algorithm used throughout this work is histogram based gradient boosting~\cite{Friedman2001}, in the implementation of the scikit-learn library~\cite{Pedregosa2011}. Its building block is the decision tree. A tree asks a sequence of simple questions about the inputs, for example whether $m_c$ lies above a certain value, and in this way divides the input space into regions, to each of which it assigns one constant output. Since a single tree gives only a coarse approximation, many trees are built one after another, and each new tree is fitted to the errors left by the previous ones. The prediction is the sum of all trees,
\begin{equation}
\hat y(x)=\hat y_0+\eta\sum_{k=1}^{K}t_k(x),
\end{equation}
where $x$ denotes the inputs, $\hat y_0$ is a constant starting value, $t_k$ is the $k$th tree and $K$ is the number of trees. The learning rate $\eta<1$ reduces the weight of each tree, so that the prediction improves in small steps. The term histogram based means that the values of each input are first grouped into bins and only the bin edges are tried as dividing points, which makes the training fast.

The same algorithm is used in two forms. As a regressor it predicts a number, such as the mass, and this form serves as the emulator of the $\Xi_b'\bar D$ analysis. As a classifier it converts the sum into the probability that a yes or no question has the answer yes, here whether a point of the $(M^2,\sqrt{s_0})$ plane is accepted, and this form is used in the $\rho$ meson and nucleon benchmark below.

The emulator has two uses. Large MC-ML samples give the global response of the mass to the QCD inputs, while a smaller set of direct MC evaluations is retained for validation. The emulator also acts as a control variate for the mean and the tail probabilities, where the direct calculation fixes the estimator and the control variate only reduces its sampling variance.

As a further consistency test, we repeat the entire procedure in the flavor symmetric limit. In practice $m_s$ is set to zero and the strange condensates are set equal to the nonstrange ones, while the contractions of the current are kept, so that the cross check probes how the flavor breaking inputs act on the mass directly and through the selection rule.

Before the procedure is applied to the pentaquark, we test it on two channels in which the answer is known. These are the fundamental $\rho$ meson sum rule, Eq.~\eqref{eq:appendix-rho-sr}, and the nucleon sum rule, Eq.~\eqref{eq:appendix-nucleon-b}, which are taken from Ref.~\cite{Leinweber1997} and written out in the Appendix. The nucleon sum rule is used at the mixing parameter $\beta=-1.2$, which that reference identifies as optimal. The OPE, the Gaussian distributions of the QCD inputs and the Borel window criteria, namely higher dimension terms below 10\% of the OPE and a continuum below 50\% of the phenomenological side, are all taken from Ref.~\cite{Leinweber1997}. For the nucleon at $\beta=-1.2$, the higher dimension fraction is evaluated at $\beta=0$, which is the refined criterion of that reference. For each of 1000 sampled QCD parameter sets, the pole residue, the mass and the continuum threshold are then obtained from a three parameter $\chi^2$ fit over the valid Borel window. A fit that ends on an edge of the parameter search range has not found an interior minimum and is therefore discarded, which removes 118 $\rho$ meson fits, 104 of them at the lower mass edge of 0.5 GeV, and 12 nucleon fits.

\begin{table}[htbp]
\centering
\caption{Benchmark against the MC analysis of Ref.~\cite{Leinweber1997}. Our values are the mean and standard deviation, and for $M_\rho$ also the median with the 16--84\% interval; $\tilde\lambda_N^2=(2\pi)^4\lambda_N^2$. Masses and thresholds are in GeV, $f_\rho^2$ in GeV$^2$ and $\tilde\lambda_N^2$ in GeV$^6$.}
\label{tab:benchmark}
\begin{tabular}{llccc}
\toprule
Channel & Quantity & This work & Ref.~\cite{Leinweber1997} & PDG~\cite{PDG2026} \\
\midrule
$\rho$ & $M_\rho$ & $0.753\pm0.119$ \ ($0.755^{+0.124}_{-0.135}$) & $0.76^{+0.12}_{-0.16}$ & 0.775 \\
 & $f_\rho^2$ & $0.0201\pm0.0049$ & $0.021\pm0.006$ & -- \\
 & $\sqrt{s_0}$ & $1.198\pm0.151$ & $1.23\pm0.17$ & -- \\
\midrule
$N$ & $M_N$ & $1.116\pm0.212$ & $1.17\pm0.26$ & 0.939 \\
 & $\sqrt{s_0}$ & $1.366\pm0.290$ & $1.53\pm0.41$ & -- \\
 & $\tilde\lambda_N^2$ & $0.144\pm0.082$ & $0.20\pm0.12$ & -- \\
\bottomrule
\end{tabular}
\end{table}

\begin{figure}[htbp]
\centering
\includegraphics[width=\linewidth, keepaspectratio]{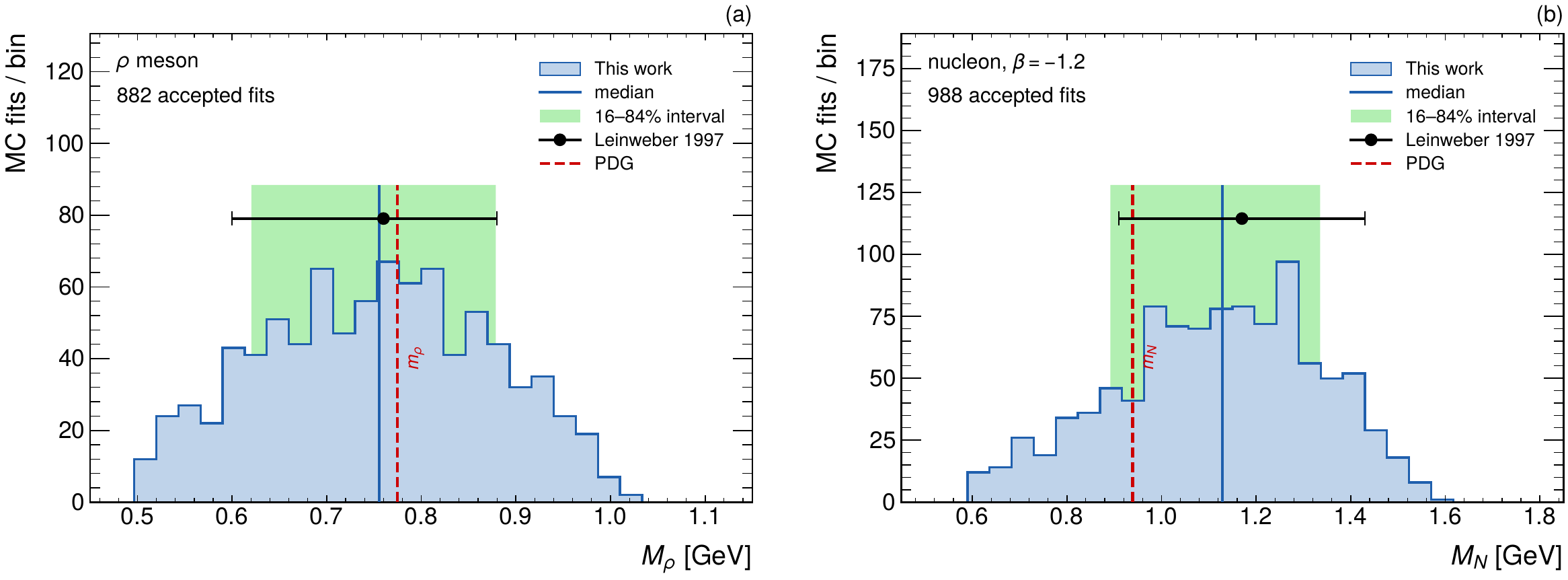}
\caption{MC mass distributions of (a) the $\rho$ meson and (b) the nucleon. The solid line is the median, the green band the 16--84\% interval, the point with error bar the result of Ref.~\cite{Leinweber1997} and the dashed line the measured mass~\cite{PDG2026}.}
\label{fig:bench_mass}
\end{figure}

Table~\ref{tab:benchmark} and Fig.~\ref{fig:bench_mass} compare the resulting distributions with those of Ref.~\cite{Leinweber1997}. The $\rho$ meson mass, $M_\rho=0.755^{+0.124}_{-0.135}$ GeV, agrees with the published $0.76^{+0.12}_{-0.16}$ GeV both in its central value and in the two one sided widths, while the measured mass lies 20 MeV above our median. The decay constant $f_\rho^2=0.0201\pm0.0049$ GeV$^2$ corresponds to $f_\rho\simeq0.142$ GeV, which is close to the experimental value $f_\rho=0.153$ GeV quoted in Ref.~\cite{Leinweber1997}. For the nucleon we find $M_N=1.116\pm0.212$ GeV, compared with the published $1.17\pm0.26$ GeV. The nucleon mass uncertainty is about 20\% in both analyses, 19\% here and 22\% in Ref.~\cite{Leinweber1997}, which that reference attributed to the sum rule itself rather than to the fit. Expressed as ratios to the published central values, the six fitted quantities lie between 0.72 and 0.99, and every one of our means falls inside the published one standard deviation band. The largest offsets, 11\% and 28\%, occur for the nucleon threshold $\sqrt{s_0}$ and residue $\tilde\lambda_N^2$, which are also the least constrained quantities of that sum rule, with published uncertainties of 27\% and 60\%.

The ML stage is tested in the same channels, where its task, as in the pentaquark analysis, is to reproduce, from a limited set of MC evaluations, the region of the $(M^2,\sqrt{s_0})$ plane in which the sum rule satisfies its working criteria. For each point of a $35\times30$ grid, 300 MC samples give the acceptance probability $P$, that is, the fraction of samples that meet the window criteria and, for the $\rho$ meson, also the stability criteria on $\chi^2$ and on the curvature of the fit. The gradient boosting classifier is trained on blocked subsets of the grid, with four of sixteen blocks held out for testing and two for validation, after which the predicted $P=0.5$ contour is compared with the MC one. Two measures quantify the agreement. The intersection over union (IoU) is the overlap of the two regions divided by their combined area, with 1 meaning identical regions. The area under the receiver operating characteristic curve (ROC AUC) measures how well the emulator separates accepted from rejected points, with 1 meaning perfect separation and 0.5 random guessing. Over the full grid, which includes the training points, the classifier reaches IoU $=0.919$ and AUC $=0.975$ for the stable region of the $\rho$ meson, and IoU $=0.952$ and AUC $=0.979$ for the valid region of the nucleon sum rule of Eq.~\eqref{eq:appendix-nucleon-a} at $\beta=-1$. On the held out blocks alone the AUC is 0.915 in both channels, while the IoU falls to 0.66 for the $\rho$ meson and 0.85 for the nucleon. The classifier still separates accepted from rejected points well, but it reproduces the extent of the region less accurately where whole blocks of the grid are missing from the training, most visibly for the $\rho$ meson. For this reason the emulator of the $\Xi_b'\bar D$ analysis is tested separately, on held out samples of that channel.

The published $\rho$ meson and nucleon masses are reproduced to within 1\% and 5\% of their central values. The pentaquark analysis shares the sampling of the QCD inputs, the selection of a window for each sample, and the training and testing of an emulator on the direct evaluations. It differs in the OPE, in the criteria, and in the extraction itself, since the mass is the ratio of two Borel integrals and $\sqrt{s_0}$ follows from the window rule, whereas in the benchmark both are parameters of a $\chi^2$ fit. The benchmark thus supports the propagation of the input uncertainties, but it does not test the threshold rule.

\section{Results and Discussion}

We first apply the criteria defined above to fix the continuum threshold and the Borel window, then examine the convergence of the OPE, the Borel stability and the uncertainties, and finally give the resulting mass and residue.

\begin{figure}[htbp]
\centering
\includegraphics[width=0.55\linewidth, keepaspectratio]{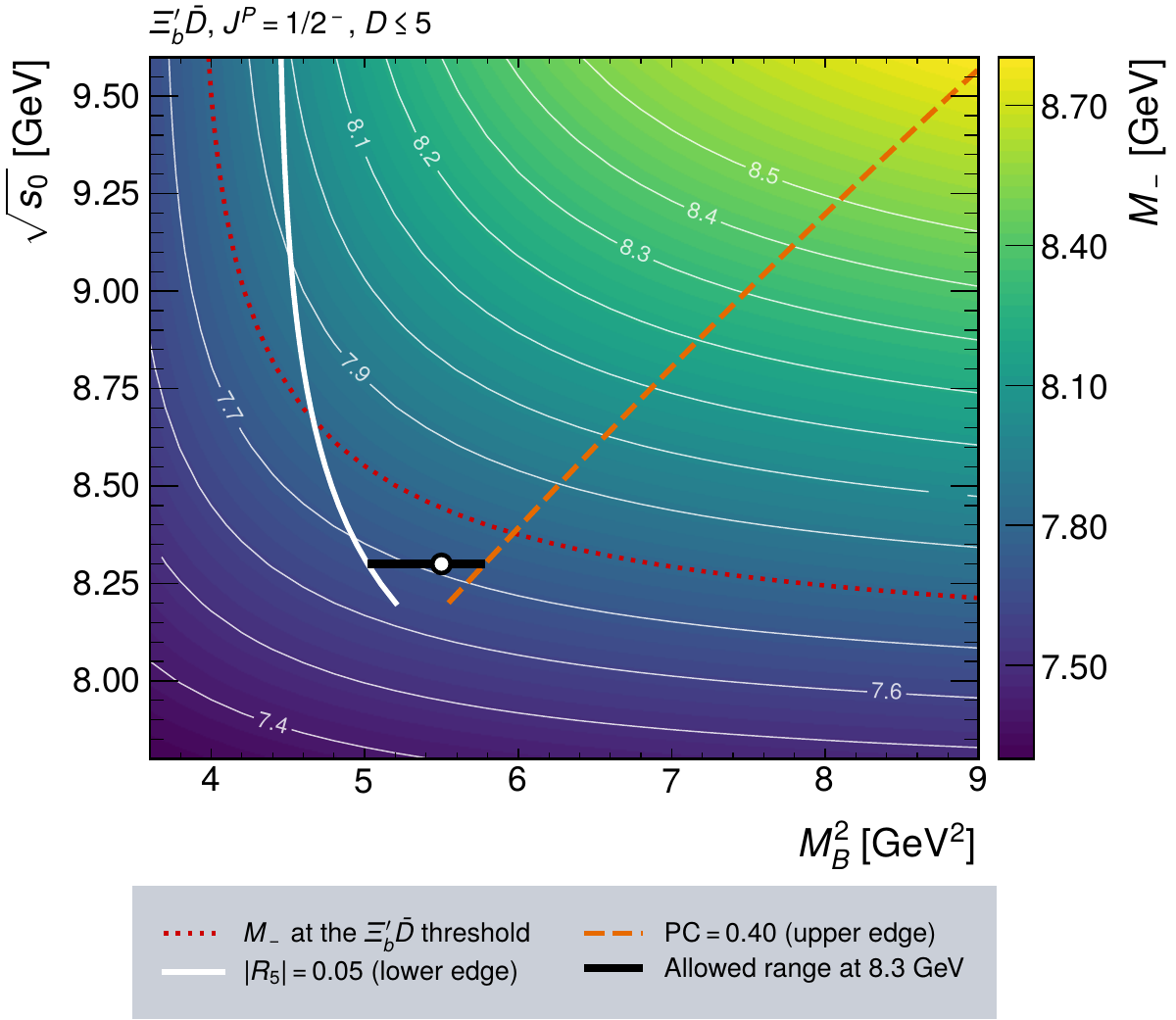}
\caption{Mass in the $(M_B^2,\sqrt{s_0})$ plane. The thick white and dashed orange curves are the $|R_5|$ and PC limits, between which all criteria hold, the black segment is the range they allow at $\sqrt{s_0}=8.3$ GeV, and the circle is the selected point. On the dotted red curve the mass equals the $\Xi_b'\bar D$ threshold.}
\label{fig:fig09_mass_map}
\end{figure}

The two criterion curves cross just above $\sqrt{s_0}=8.1$ GeV. At the next scanned threshold both criteria are satisfied only in an interval narrower than $W_{\min}$, whereas at $\sqrt{s_0}=8.3$ GeV the allowed interval reaches the required width, so that this value is selected. Five independent integration sequences give the same threshold and the same window. Figure~\ref{fig:fig09_mass_map} shows the mass surface, the criterion edges and the range that they allow at the selected threshold.

The criteria exclude low thresholds but not high ones, and every larger value up to the end of the scan at $\sqrt{s_0}=9.6$ GeV, where the mass reaches 8.557 GeV, also satisfies them. When the threshold is raised, the window widens and the pole contribution at its center grows, while the mass follows the threshold upwards, by about 59 MeV per 0.1 GeV near the selected point. The mass passes the nominal $\Xi_b'\bar D$ threshold of 7.800 GeV, built from the measured hadron masses~\cite{PDG2026}, at most 0.2 GeV above the selected value of $\sqrt{s_0}$. The change of the mass across the window also grows with the threshold, even when it is compared over intervals of equal width, so that no stationary point or plateau singles out a threshold. The prescription of the lowest admissible threshold resolves this ambiguity by convention.

\begin{figure}[htbp]
\centering
\includegraphics[width=0.55\linewidth, keepaspectratio]{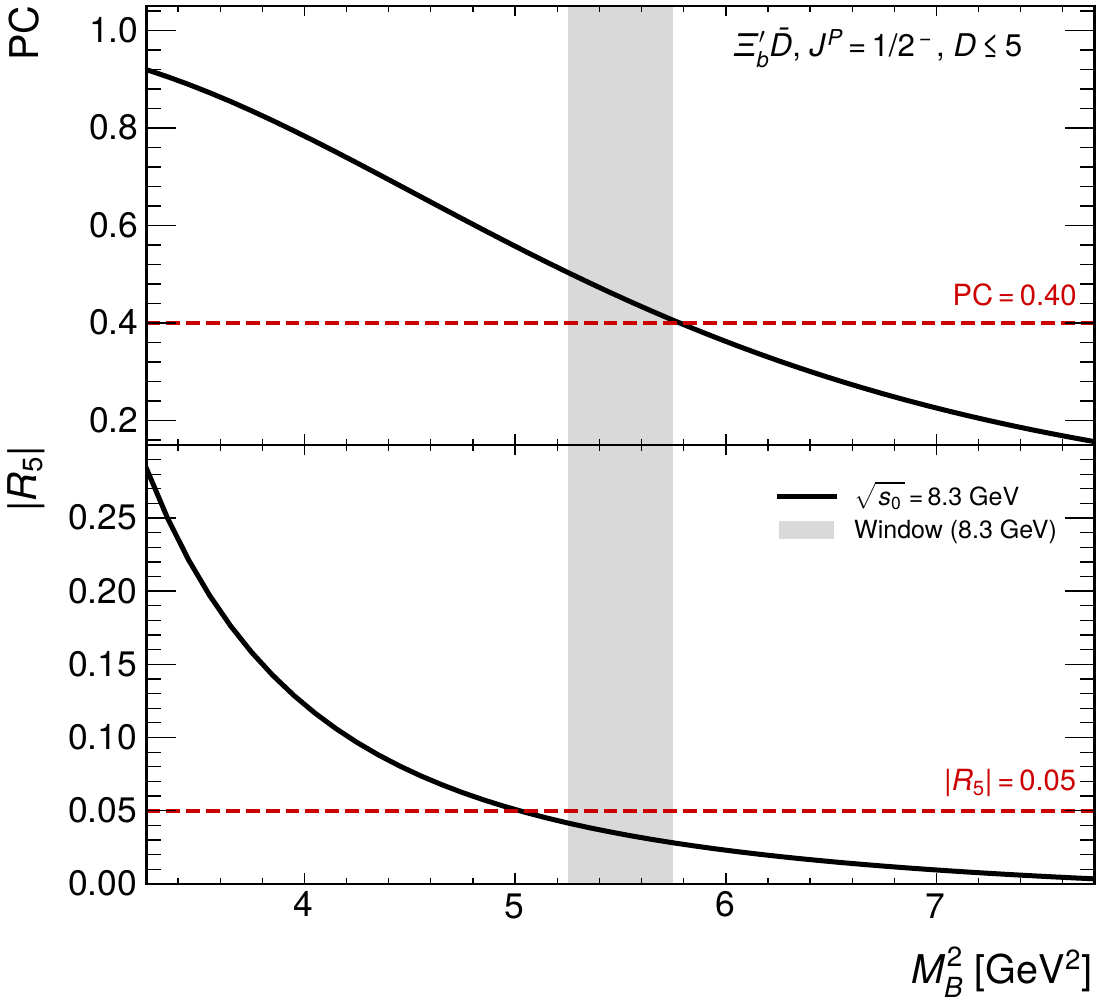}
\caption{Pole contribution (upper) and $|R_5|$ (lower) versus $M_B^2$. The grey band is the selected window at $\sqrt{s_0}=8.3$ GeV.}
\label{fig:fig01_borel_window}
\end{figure}

\begin{figure}[htbp]
\centering
\includegraphics[width=0.55\linewidth, keepaspectratio]{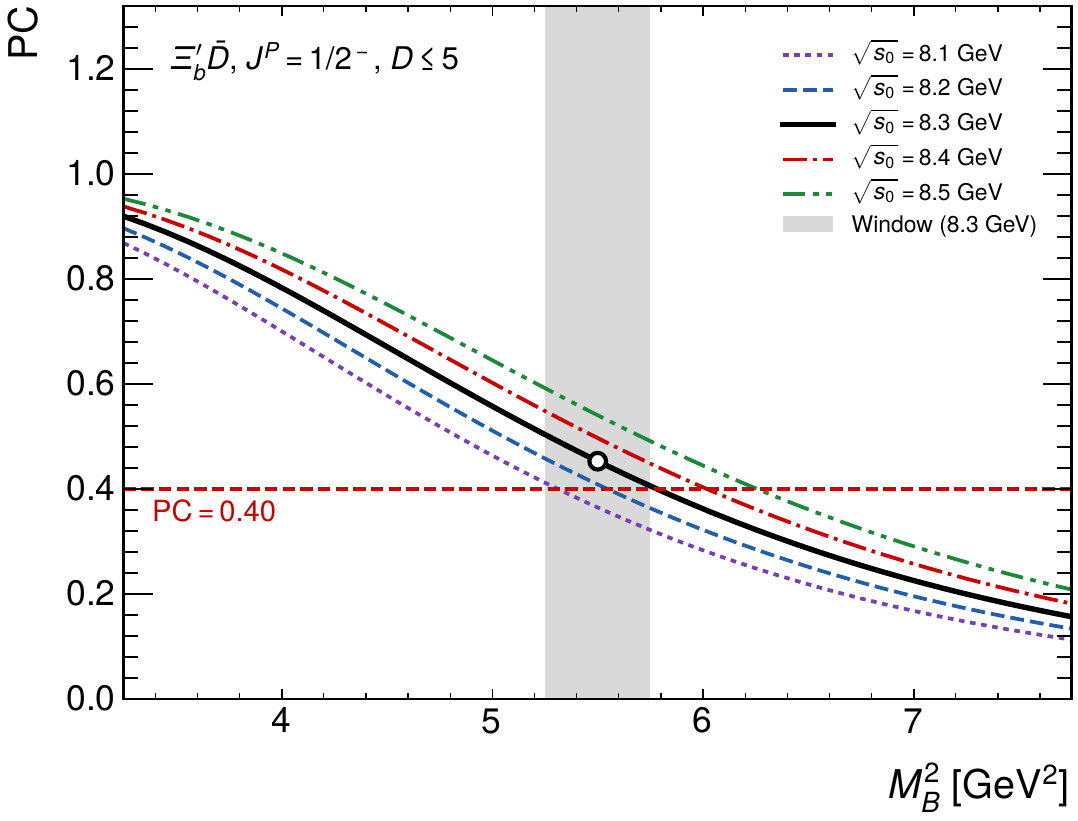}
\caption{Pole contribution versus $M_B^2$ for the scanned thresholds. The dashed line is $\mathrm{PC}=0.40$, the grey band is the window at 8.3 GeV, and the circle marks the central point.}
\label{fig:fig06_pole_contribution}
\end{figure}

Figure~\ref{fig:fig01_borel_window} shows the selected Borel window as the overlap of the two imposed criteria. The pole contribution closes the window from above, whereas the dimension five share sets the lower edge. As Fig.~\ref{fig:fig06_pole_contribution} shows, every pole contribution curve falls with increasing $M_B^2$ and rises with the threshold.

\begin{figure}[htbp]
\centering
\includegraphics[width=0.55\linewidth, keepaspectratio]{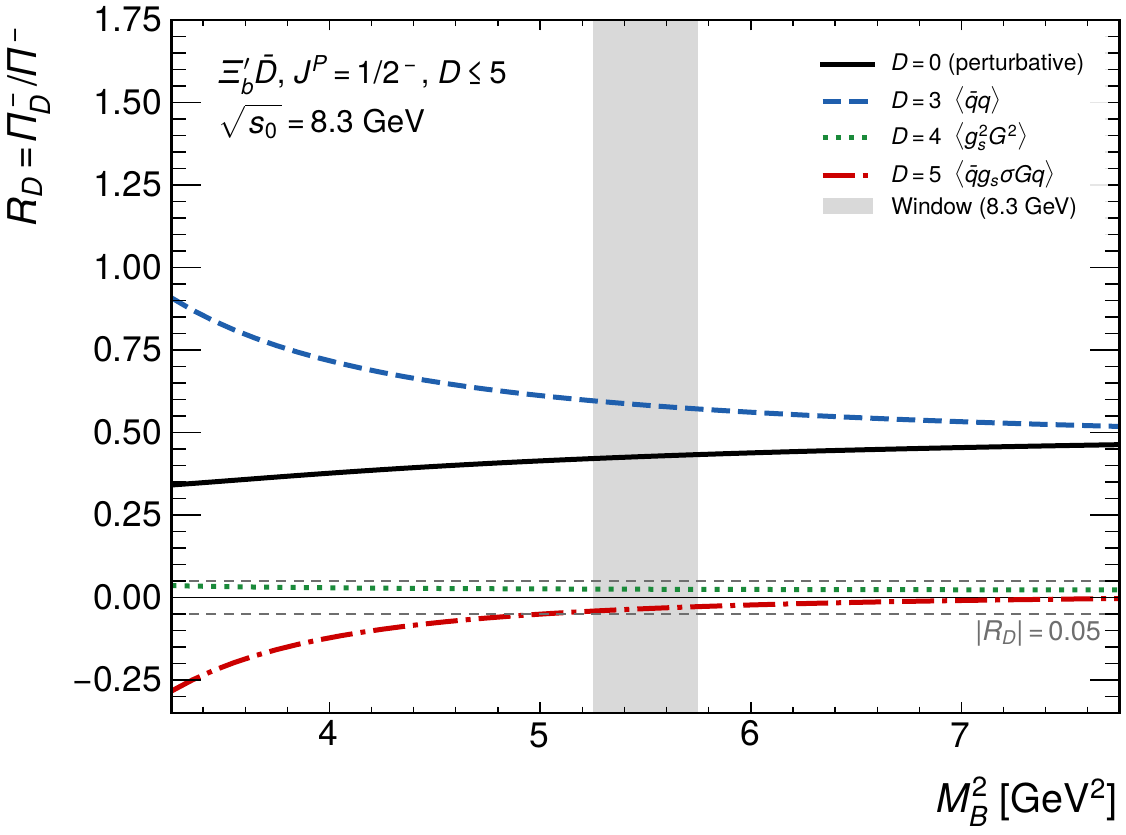}
\caption{Shares of the $D=0,3,4,5$ terms in $\Pi^-$ versus $M_B^2$ at $\sqrt{s_0}=8.3$ GeV. The dashed lines mark $|R_D|=0.05$, and the band is the selected window.}
\label{fig:fig03_ope_convergence}
\end{figure}

Figure~\ref{fig:fig03_ope_convergence} shows the shares of the OPE terms. The dimension three quark condensates supply more than half of the sum rule at the selected point, whereas the dimension four and dimension five terms are small. When the mass is rebuilt sector by sector, the quark condensates lower it, the gluon condensate leaves it almost unchanged, and the mixed condensates raise it by 51 MeV. This last shift is smaller than the total uncertainty of the mass given below but of the same order. The error budget does not include an uncertainty from the truncation at $D=5$.

\begin{figure}[htbp]
\centering
\includegraphics[width=\linewidth, keepaspectratio]{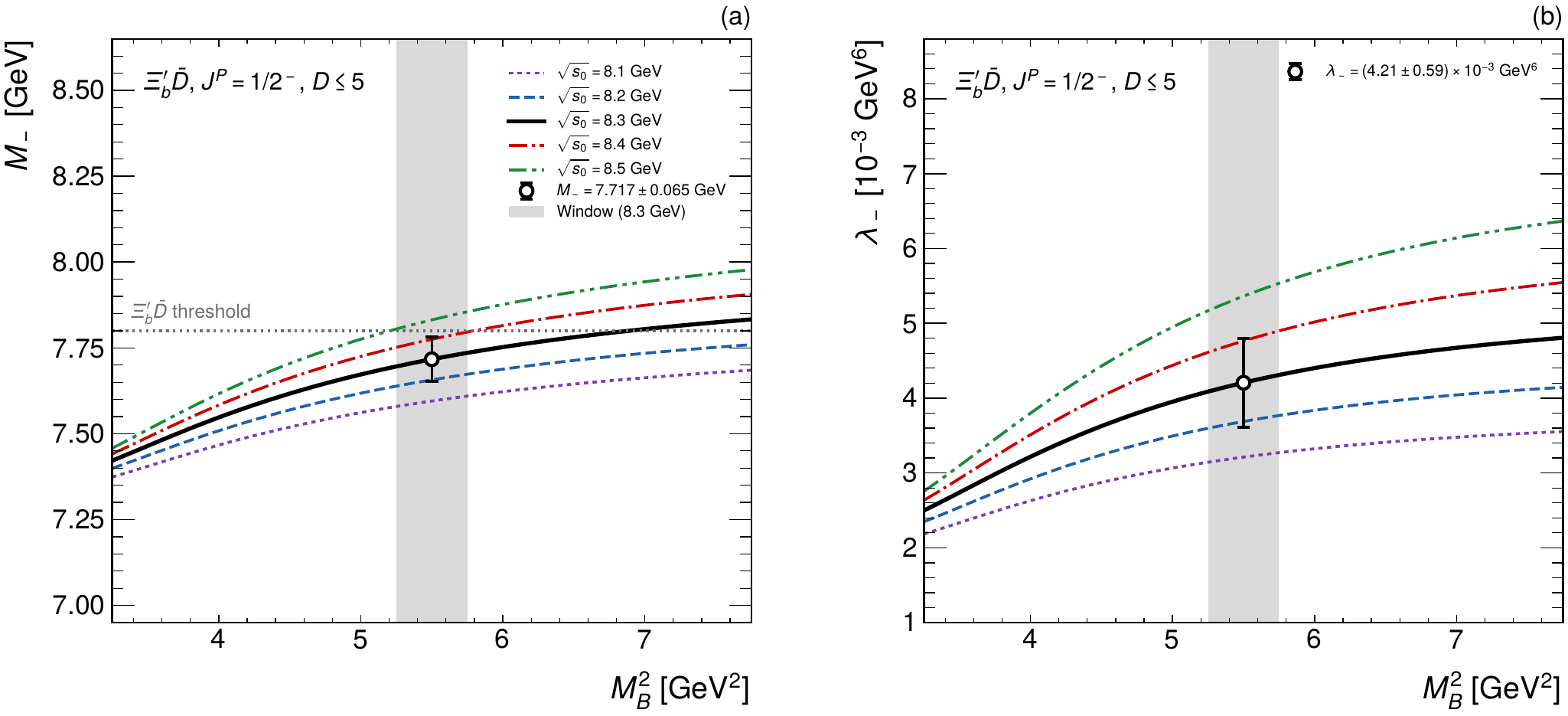}
\caption{(a) Mass and (b) residue versus $M_B^2$ for the scanned thresholds. The grey band is the window at 8.3 GeV, the circle the selected result, and the dotted line the $\Xi_b'\bar D$ threshold.}
\label{fig:fig02_mass_residue}
\end{figure}

Figure~\ref{fig:fig02_mass_residue} shows the Borel stability of the mass and the residue. The mass rises by less than 1\% across the selected window, whereas the residue rises by 5\%. The curves for different thresholds remain separated over the whole range, which is the threshold dependence described above.

\begin{figure}[htbp]
\centering
\includegraphics[width=\linewidth, keepaspectratio]{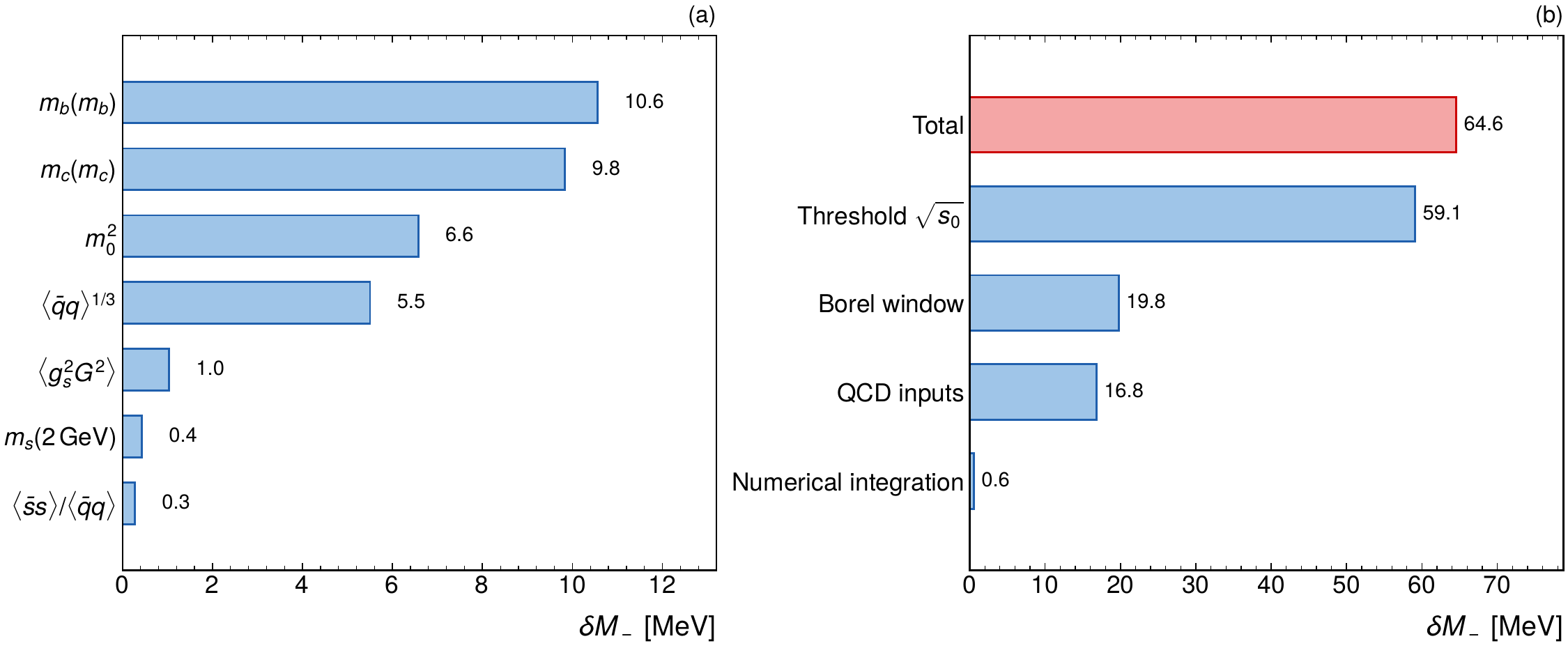}
\caption{Mass uncertainty budget for the selected window: (a) individual QCD inputs and (b) grouped sources and their total.}
\label{fig:fig11_uncertainty_budget}
\end{figure}

The four uncertainty groups are varied independently and combined in quadrature, and Fig.~\ref{fig:fig11_uncertainty_budget} shows the individual and grouped contributions to the mass. The continuum threshold gives by far the largest one. The Borel window and the QCD inputs follow with comparable contributions, whereas the numerical integration is negligible. The threshold is also the largest source for the residue. Among the QCD inputs, the bottom and charm quark masses contribute most, followed by the mixed condensate parameter $m_0^2$ and the quark condensate. This budget describes the neighborhood of the selected point. It contains neither the choice of the criteria, nor the terms beyond $D=5$, nor the choice of the scale at which the inputs are taken.

Unlike the one at a time variations, which are made at a fixed window and threshold, the direct MC calculation propagates the sampled QCD inputs together through the complete selection for every sample. All 1000 samples admit a window, and the resulting mean values and standard deviations are listed in Table~\ref{tab:analysis_dmax5}.
The median of the mass agrees with the central result within 3 MeV, but the MC width is several times larger than the QCD input contribution obtained at a fixed window. The difference arises because a change of the inputs moves the $|R_5|$ and PC edges and with them the selected threshold, to which the mass is sensitive. We therefore quote both uncertainties. The first describes the selected working point, and the MC width describes the response of the complete procedure to the QCD inputs. Since the two partly describe the same input variations, they should not be added. The ensemble extends to both sides of the nominal two hadron threshold, with 86\% of the samples below it, and this fraction holds only for the adopted rule. When the $|R_5|$ limit is tightened to 0.03 or relaxed to 0.10, the whole distribution moves by more than its width, and for the stricter limit its mean lies above the two hadron threshold. The ensemble also supplies the training and held out data for the ML extension.

Table~\ref{tab:analysis_dmax5} collects the results of this analysis. The isoscalar $b\bar{c}sud$ current gives a negative parity mass of $7.717 \pm 0.065$ GeV, which lies 83 MeV below the nominal $\Xi_b'\bar D$ threshold. This distance is 1.3 times the quoted uncertainty, so that the two are compatible. Since the mass is set by the choice of the lowest admissible threshold, we do not interpret it as evidence for a bound state.

\begin{table}[H]
\centering
\caption{Selected working point: extracted observables with the direct MC result (top), Borel window and threshold with the pole contribution and mass across the window (middle), and the share of each OPE term in $\Pi^-$ at $M_B^2=5.5$ GeV$^2$ (bottom). Masses are in GeV, $M_B^2$ in GeV$^2$ and the residue in $10^{-3}$ GeV$^6$. The MC entries are the mean and standard deviation.}
\label{tab:analysis_dmax5}
\begin{tabular}{lc}
\toprule
Quantity & Value \\
\midrule
Mass (GeV) & $7.717 \pm 0.065$ \\
Mass, direct MC (GeV) & $7.727 \pm 0.079$ \\
Pole residue ($10^{-3}$ GeV$^6$) & $4.21 \pm 0.59$ \\
Pole residue, direct MC ($10^{-3}$ GeV$^6$) & $4.32 \pm 0.50$ \\
Two hadron threshold (GeV) & 7.800 \\
\midrule
Borel window (GeV$^2$) & 5.25 to 5.75 \\
Continuum threshold $\sqrt{s_0}$ (GeV) & 8.3 \\
PC at central point & 0.453 \\
PC across window & 0.504 to 0.406 \\
Mass across window (GeV) & 7.696 to 7.736 \\
\midrule
Perturbative fraction & $+0.427$ \\
Dimension three fraction & $+0.582$ \\
Dimension four fraction & $+0.025$ \\
Dimension five fraction & $-0.034$ \\
\bottomrule
\end{tabular}
\end{table}

The acceptance levels are themselves a choice, and Table~\ref{tab:criteria} shows what happens when they are varied and the threshold rule is applied again. A stricter PC limit raises the selected threshold and the mass, and for $\mathrm{PC}\geq0.50$ the mass already lies above the two hadron threshold. The limit on $|R_4|$ is kept at 0.05, since it does not restrict the window of the negative parity state in any of these cases. A stricter $|R_5|$ limit also raises the mass, whereas a looser one lowers it, and for the loosest limit the selected continuum threshold lies below the two hadron threshold itself. At the fixed threshold of the selected point, the variants that still admit a window of the required width change the mass by at most 70 MeV, which shows that the criteria act on the mass mainly through the threshold they select. This dependence on the prescription is not part of the quoted uncertainty and can exceed it.

\begin{table}[htbp]
\centering
\caption{Variation of the acceptance criteria with the threshold rule applied again, for $W_{\min}=0.5$ GeV$^2$. The shift is relative to the selected result in the first row.}
\label{tab:criteria}
\begin{tabular}{lcccc}
\toprule
Criteria & $\sqrt{s_0}$ (GeV) & Window (GeV$^2$) & $M_-$ (GeV) & Shift (MeV) \\
\midrule
$\mathrm{PC}\geq0.40$, $|R_4|,|R_5|\leq0.05$ & 8.3 & 5.25--5.75 & 7.717 & -- \\
$\mathrm{PC}\geq0.35$ & 8.2 & 5.25--5.75 & 7.657 & $-60$ \\
$\mathrm{PC}\geq0.45$ & 8.4 & 5.0--5.5 & 7.752 & $+35$ \\
$\mathrm{PC}\geq0.50$ & 8.5 & 5.0--5.5 & 7.805 & $+88$ \\
$|R_5|\leq0.03$ & 8.4 & 5.5--6.0 & 7.796 & $+79$ \\
$|R_5|\leq0.10$ & 8.1 & 4.5--5.25 & 7.562 & $-155$ \\
$|R_5|\leq0.25$ & 7.7 & 3.75--4.25 & 7.275 & $-442$ \\
\bottomrule
\end{tabular}
\end{table}

\begin{figure}[htbp]
\centering
\includegraphics[width=0.55\linewidth, keepaspectratio]{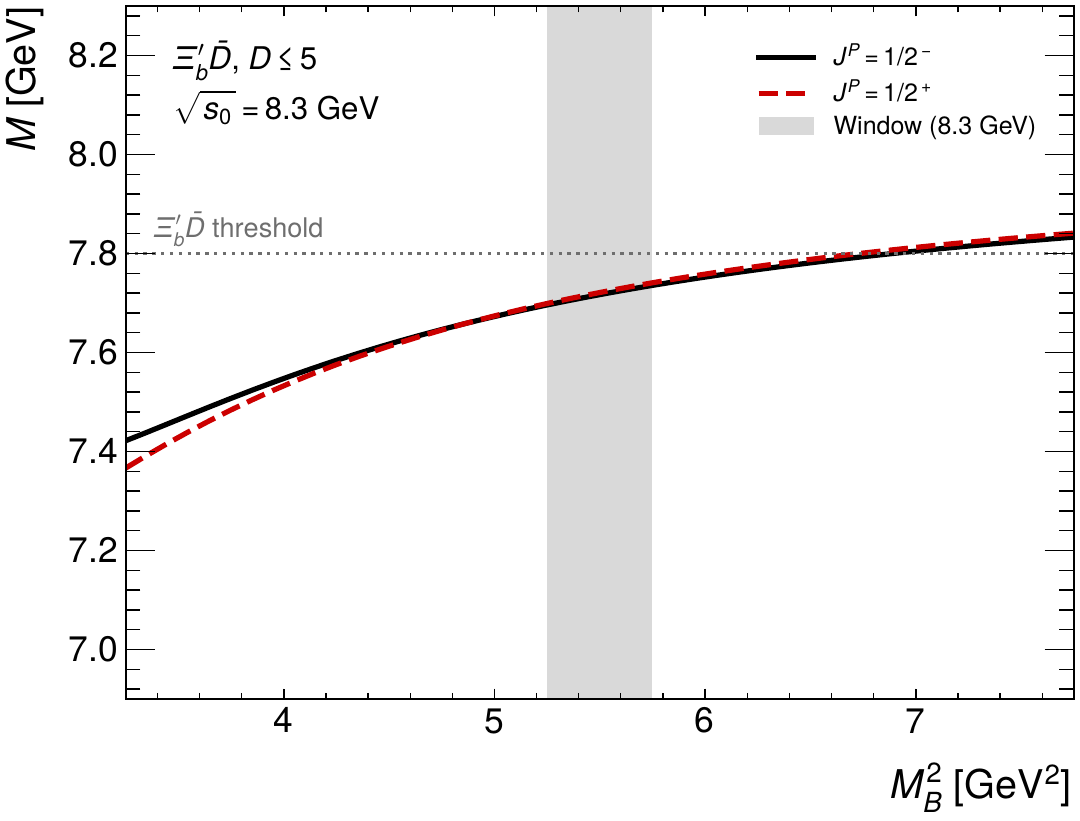}
\caption{Negative and positive parity masses versus $M_B^2$ at the common threshold $\sqrt{s_0}=8.3$ GeV. The grey band is the negative parity window, and the dotted line the $\Xi_b'\bar D$ threshold.}
\label{fig:fig12_parity_control}
\end{figure}

The positive parity projection provides a further test, because two physical states of opposite parity should in general have different masses. Figure~\ref{fig:fig12_parity_control} compares the two projections at the same threshold. At the selected point the positive parity mass is only 4 MeV above the negative parity one, well within the uncertainty. The two masses thus follow the common threshold and do not show a parity splitting. When the criteria are applied to $\rho^+$ on its own, the rule selects a much higher threshold, $\sqrt{s_0}=9.3$ GeV, and therefore a higher mass, $M_+\simeq8.5$ GeV. With the limit on $|R_5|$ alone, a window would already open at $\sqrt{s_0}=7.6$ GeV, but the dimension four share is about 0.17 there. Since the higher value of $M_+$ comes from the higher threshold, we do not interpret it as a parity splitting.

\subsection{ML assisted analysis}

\begin{figure}[htbp]
\centering
\includegraphics[width=\linewidth, keepaspectratio]{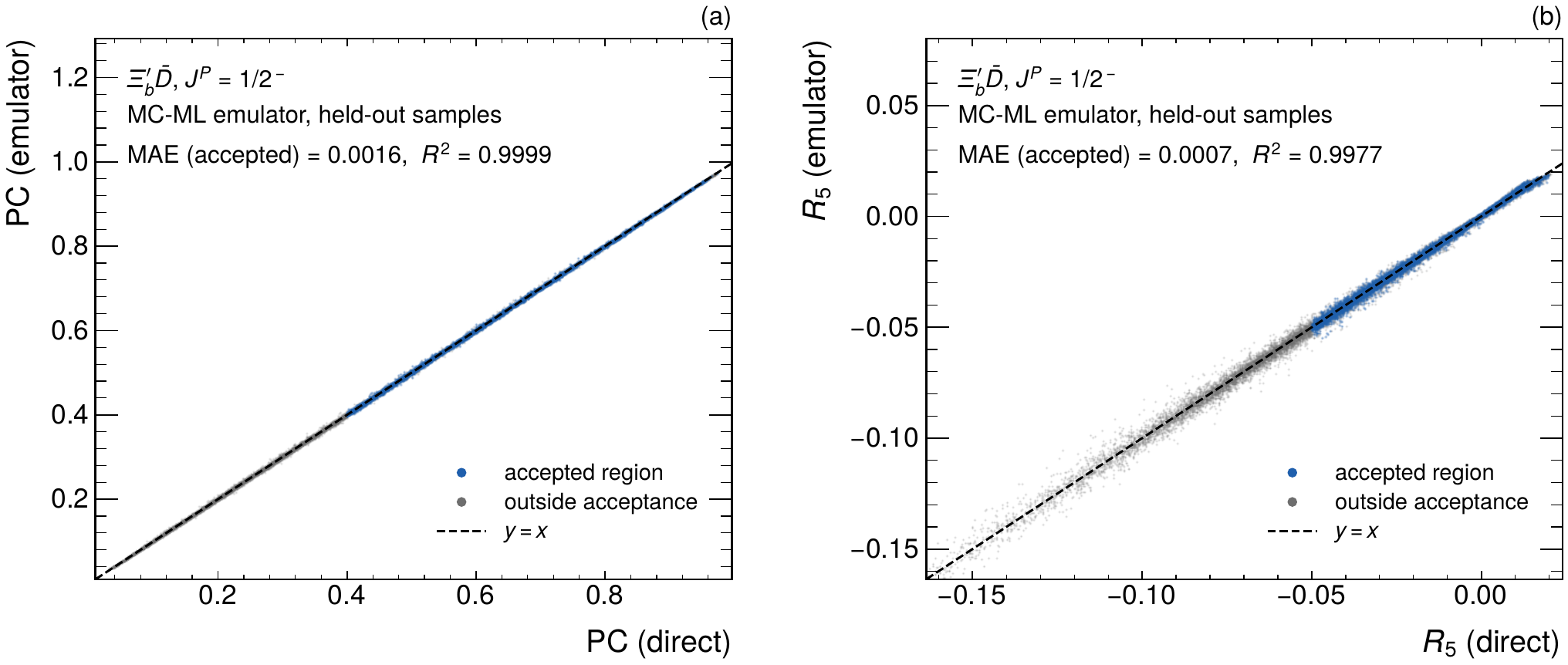}
\caption{Held out test of the ML emulator for the pole contribution and $R_5$.}
\label{fig:ml_acceptance_validation}
\end{figure}

The emulator consists of four histogram based gradient boosting regressors, the algorithm described in Section~\ref{sec:benchmark}. They predict the mass, the logarithm of the residue, the pole contribution and $R_5$, each as a function of $M_B^2$, $\sqrt{s_0}$ and the seven QCD inputs. The emulator is trained on 750 of the direct samples, and the remaining 250 are held out. Each tree has at most 63 final regions and the learning rate is $\eta=0.08$. New trees are added until the error on a tenth of the training data, set aside for this purpose, no longer decreases, which happens after 100 to 302 trees, depending on the predicted quantity. The window is then selected from the emulated curves with the same rule as in the direct calculation, except that $R_4$ is not emulated. Its limit has almost no effect on the selection, since in the direct MC it changes the selected window or threshold in only 4 of the 1000 samples. As Fig.~\ref{fig:ml_acceptance_validation} shows, the predictions for the pole contribution and the dimension five fraction stay close to the diagonal throughout the accepted domain on which the subsequent MC-ML analysis is based.

\begin{figure}[htbp]
\centering
\includegraphics[width=\linewidth, keepaspectratio]{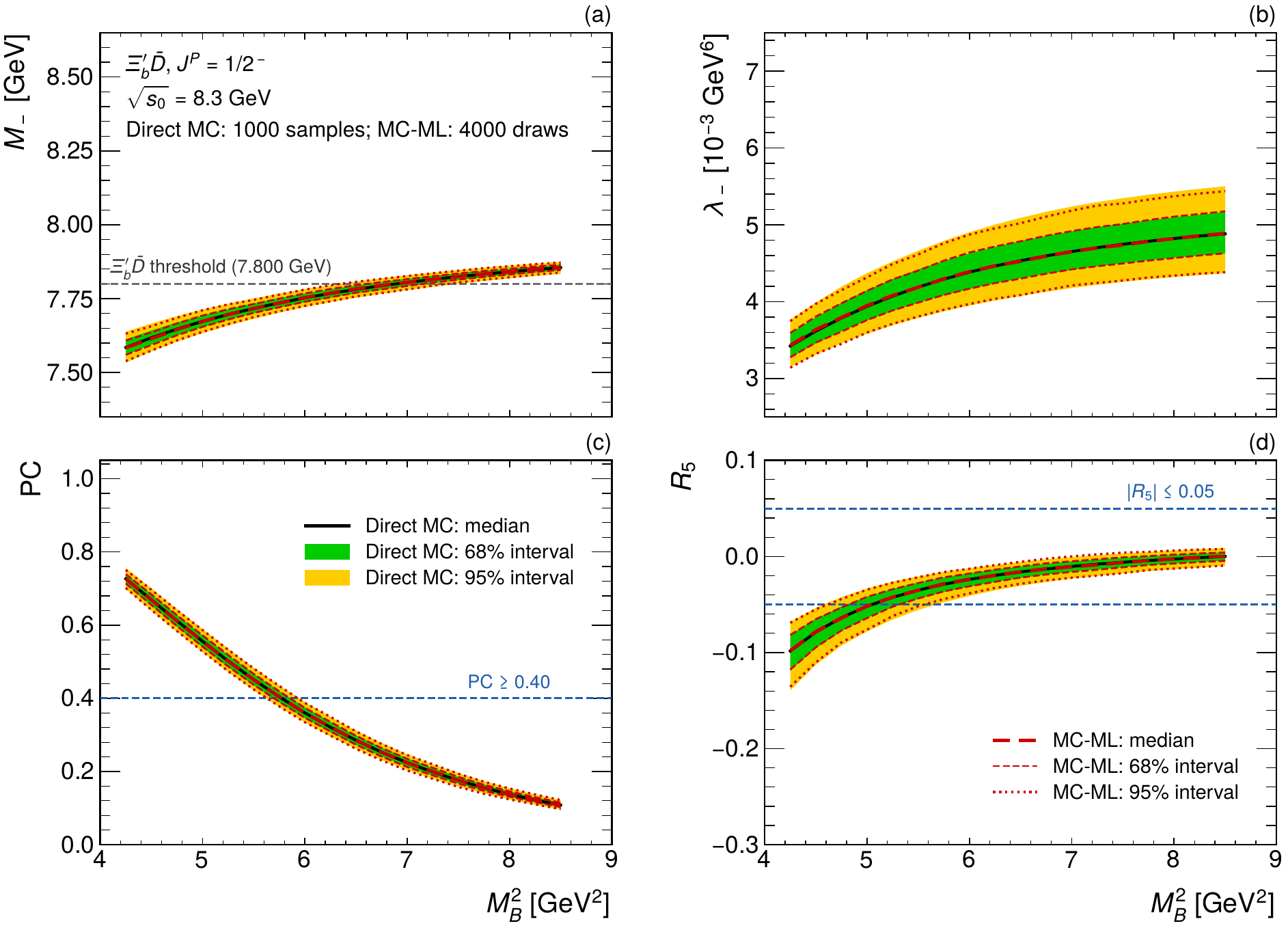}
\caption{Direct MC and MC-ML Borel curves over the sampled input ranges at $\sqrt{s_0}=8.3$ GeV.}
\label{fig:ml_borel_validation}
\end{figure}

The same comparison can be made directly at the level of the Borel curves. In Fig.~\ref{fig:ml_borel_validation}, the direct MC and MC-ML medians, together with their 68 and 95 percent intervals, closely follow each other for the mass, the residue, the pole contribution and the dimension five fraction. This agreement shows that the emulator preserves the Borel dependence on which the window selection relies.

A stricter test is the selection itself, because a small error in PC or $R_5$ can change the width of the window and with it the selected threshold. For the held out samples the emulator selects the same threshold as the direct calculation in 87\% of the cases and a neighboring one in the others, and the selected masses differ by 12 MeV on average. The ensembles as a whole agree more closely, and the mean mass from $10^5$ MC-ML samples differs from the direct MC value by only 2 MeV, although its distribution is slightly narrower. Because individual samples can still differ in the selected threshold, the direct MC remains the reference result.

Table~\ref{tab:computation_times} compares the computation times. The exact tabulation of the spectral densities is already much faster than the pointwise evaluation of the moments, and the emulator reduces the time per sample further. For 1000 samples the tabulation is sufficient, and since the training itself uses direct samples, the emulator pays off only for larger designs, such as the $10^5$ MC-ML samples and the Sobol design discussed below.

\begin{table}[htbp]
\centering
\caption{Computation times in a single process on an Apple M4 Pro. Entries for many samples are scaled from the time of one sample, and emulator times exclude training.}
\label{tab:computation_times}
\begin{tabular}{lccc}
\toprule
Task & Pointwise engine & Exact tabulation & ML emulator \\
\midrule
One sample & 425 s & 0.50 s & 3.6 ms \\
MC-ML, $10^5$ samples & 1.3 yr & 14 h & 358 s \\
Sobol design, 36864 runs & 0.5 yr & 5.1 h & 132 s \\
\bottomrule
\end{tabular}
\end{table}

To find which QCD input affects the mass most when all of them vary together, we use the method of Sobol~\cite{Sobol2001}, with the indices computed as in Ref.~\cite{Saltelli2010}. The method divides the variance of the mass among the inputs. The first order index $S_i$ is the fraction of the variance that is due to input $i$ alone, while the total index $S_{T,i}$ also includes its combined effects with the other inputs. An input with a larger index is therefore more important. Since a combined effect is counted for each input that takes part in it, the total indices can sum to more than one.

\begin{figure}[htbp]
\centering
\includegraphics[width=\linewidth, keepaspectratio]{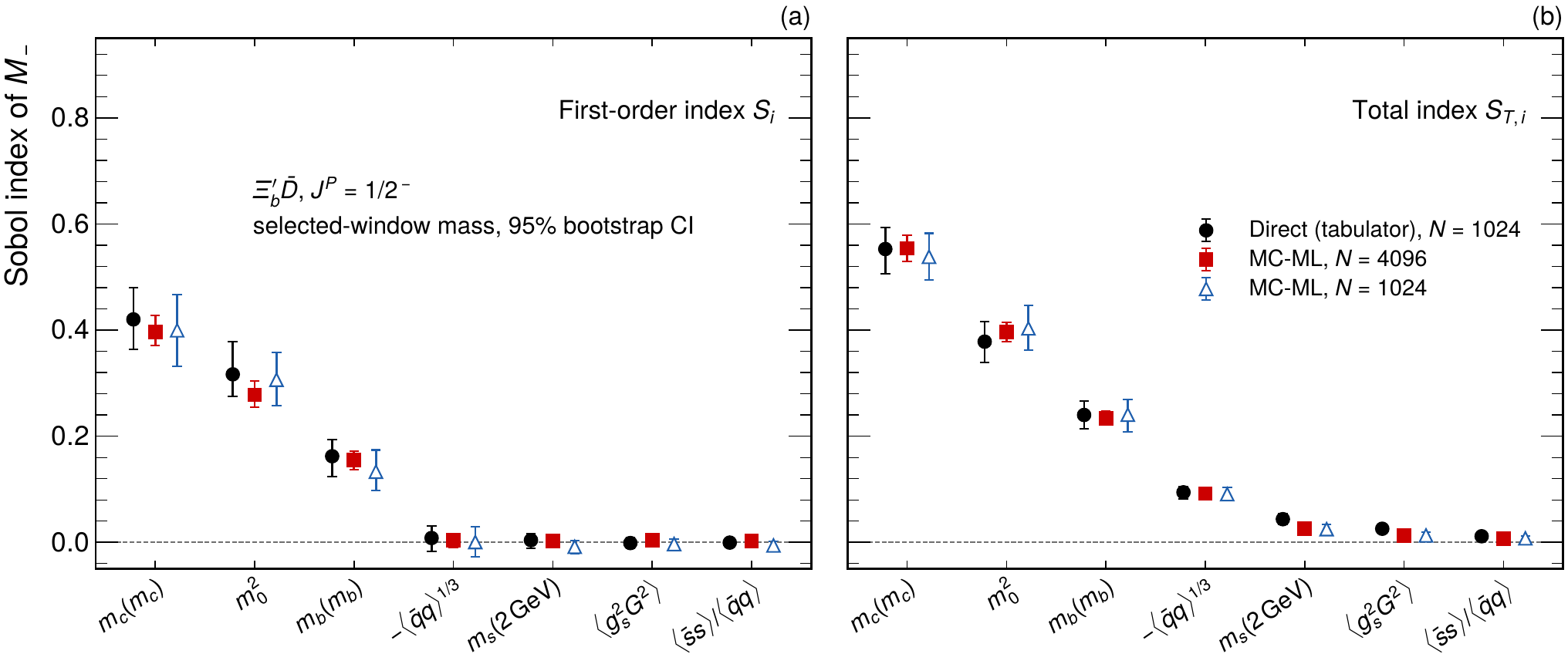}
\caption{(a) First order index $S_i$ and (b) total index $S_{T,i}$ of the mass for the seven QCD inputs, from direct and MC-ML samples with base sample size $N$. A larger index means a more important input. The error bars are 95\% bootstrap intervals.}
\label{fig:ml_sobol}
\end{figure}

The global Sobol analysis in Fig.~\ref{fig:ml_sobol} includes the interactions among the inputs and the response of the selected window, both of which are absent from the one at a time variations. The charm quark mass has the largest effect on the selected window mass, followed by the mixed condensate parameter $m_0^2$ and the bottom quark mass, whereas the other four inputs have only a small effect. The order differs from that of the one at a time budget because the inputs also move the edges of the window, and the selected threshold is most strongly correlated with $m_c$ and $m_0^2$. The sum of the first order indices is below one and that of the total indices above one, which means that interactions among the inputs, generated by the discrete choice of the threshold, are not negligible. The direct and MC-ML estimates agree within the bootstrap intervals for the leading inputs.

\begin{figure}[htbp]
\centering
\includegraphics[width=\linewidth, keepaspectratio]{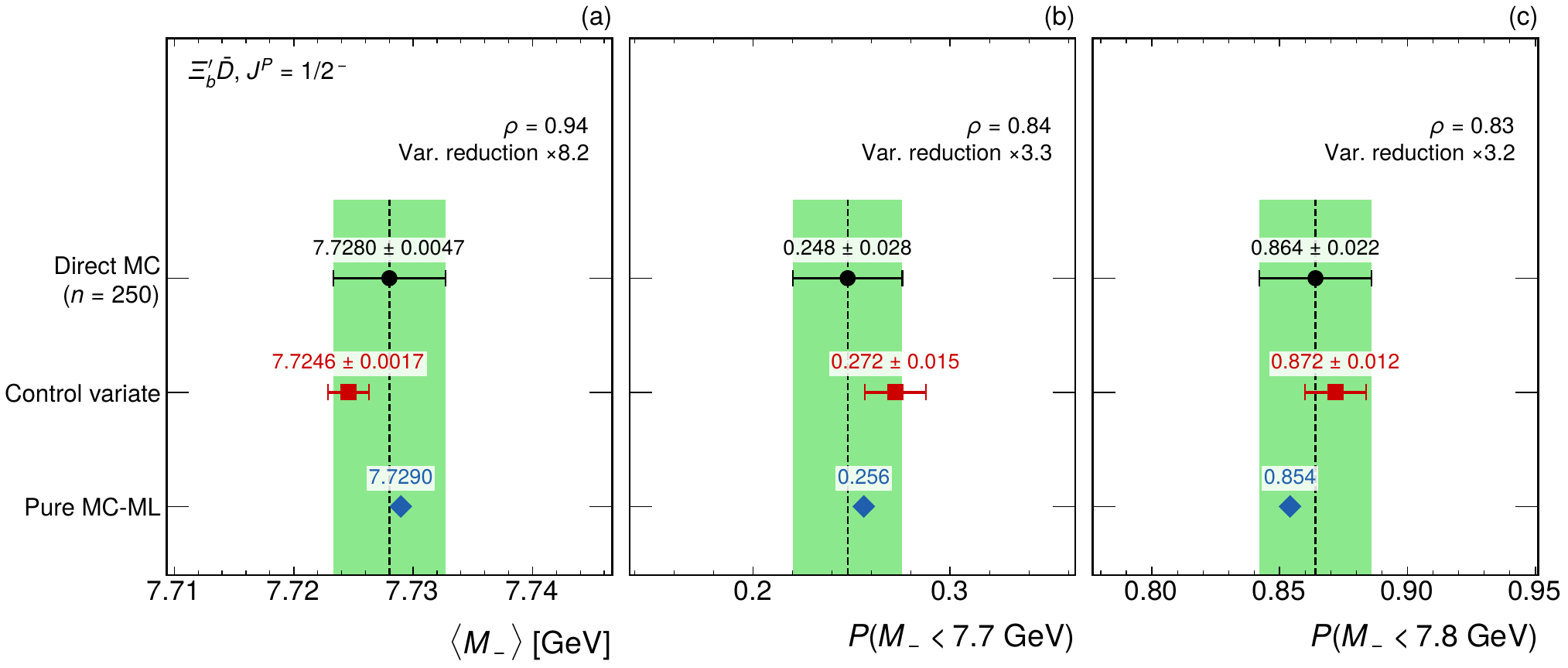}
\caption{Mean mass and two cumulative probabilities from held out direct MC, control variate and MC-ML estimates.}
\label{fig:ml_control_variate}
\end{figure}

For statistical estimation, the emulator is most useful as a control variate. On the held out samples, the control variate estimator reduces the variance of the mean by a factor of about 8.2, and the variances of the two cumulative probabilities by a factor of about 3. As Fig.~\ref{fig:ml_control_variate} shows, the control variate estimates remain compatible with the direct MC values within one statistical standard deviation. The pure MC-ML mean is slightly higher than the direct one on the same held out inputs, by about two standard errors, and its distribution is about 9\% narrower.

\begin{figure}[htbp]
\centering
\includegraphics[width=\linewidth, keepaspectratio]{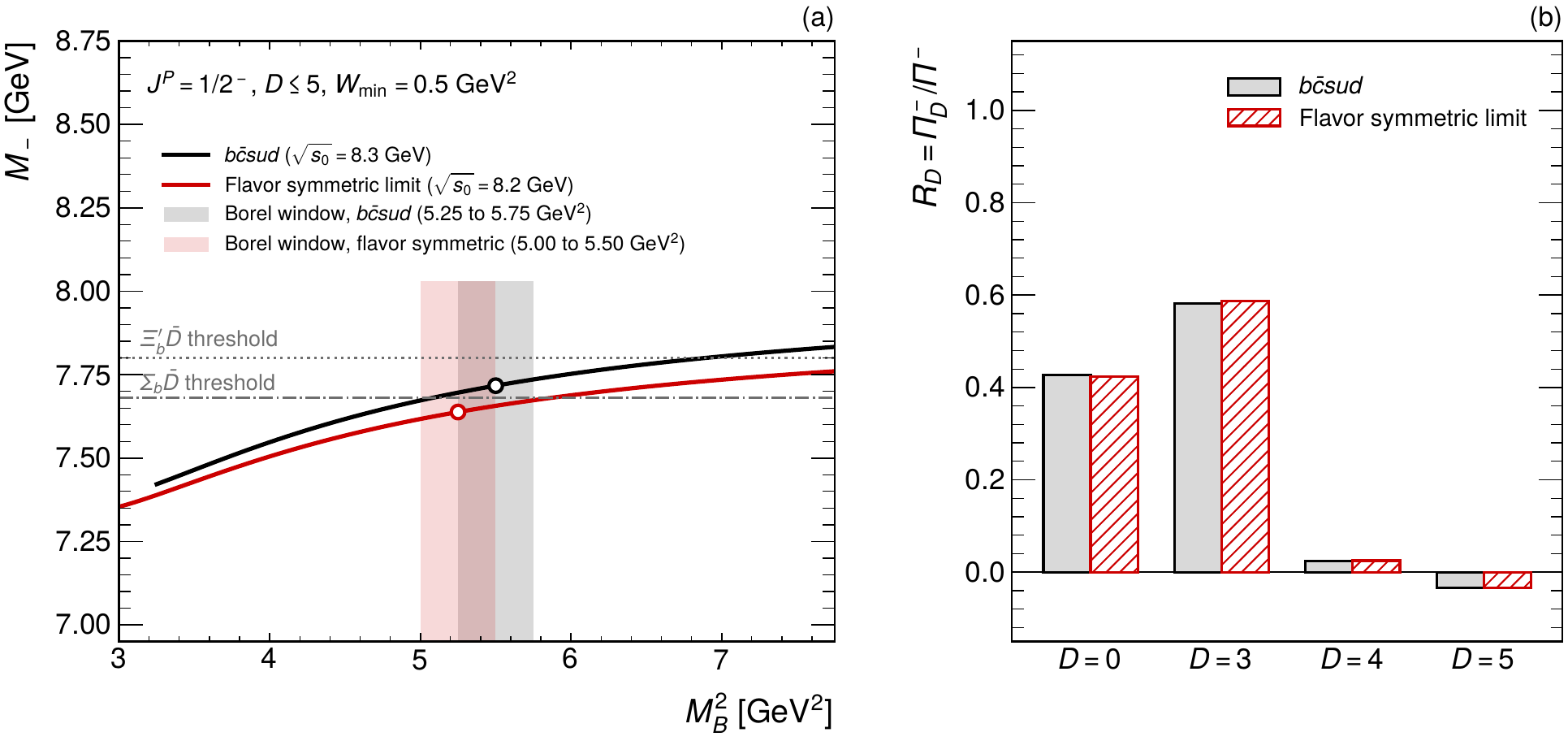}
\caption{Physical and flavor symmetric analyses at their selected windows: (a) mass curves with the $\Xi_b'\bar D$ (dotted) and $\Sigma_b\bar D$ (dash-dotted) thresholds and (b) OPE shares at the central points. The grey and light red bands are the selected Borel windows of the physical and flavor symmetric analyses, 5.25 to 5.75 GeV$^2$ and 5.0 to 5.5 GeV$^2$, which overlap between 5.25 and 5.5 GeV$^2$. The circles mark the central points.}
\label{fig:fig14_su3_comparison}
\end{figure}

In the flavor symmetric cross check, whose selected point is listed in Table~\ref{tab:analysis_su3}, the mass is lower by 79 MeV, and this shift comes almost entirely from the selection of the window and of the continuum threshold. In this limit $m_s=0$, so the terms that need $m_s^2$ as a regulator are absent. Applying the flavor replacement at the fixed point of the physical analysis changes the mass by less than 1 MeV. When the criteria are reapplied at the same threshold, the window moves to lower $M_B^2$, which accounts for about a quarter of the shift. The rest comes from the lowest admissible threshold, which falls by 0.1 GeV. Figure~\ref{fig:fig14_su3_comparison} compares the two mass curves and their OPE fractions at the respective working points, together with the $\Xi_b'\bar D$ threshold and the $\Sigma_b\bar D$ threshold at 7.680 GeV, which is the relevant one when the strange quark is replaced by a light quark. The mass difference between the two cases is therefore a property of the selection rule more than of the flavor breaking inputs.

\begin{table}[htbp]
\centering
\caption{Selected working point in the flavor symmetric limit. Masses are in GeV and $M_B^2$ in GeV$^2$.}
\label{tab:analysis_su3}
\begin{tabular}{lc}
\toprule
Quantity & Value \\
\midrule
Mass (GeV) & $7.638 \pm 0.064$ \\
Borel window (GeV$^2$) & 5.0 to 5.5 \\
Continuum threshold $\sqrt{s_0}$ (GeV) & 8.2 \\
PC at central point & 0.455 \\
Dimension three fraction & $+0.586$ \\
\bottomrule
\end{tabular}
\end{table}

\section{Conclusion}

We have analyzed the isoscalar $\Xi_b'\bar D$ current with a QCD sum rule through dimension five. The lowest continuum threshold that satisfies the pole contribution and OPE convergence criteria gives a negative parity mass of $M_-=7.717\pm0.065$ GeV, and repeating the complete selection over the sampled QCD inputs gives $7.727\pm0.079$ GeV.

The mass lies below the $\Xi_b'\bar D$ threshold by only 1.3 times its uncertainty, and we do not read it as a bound state. The criteria set a lower limit on $\sqrt{s_0}$ but no upper one, and the mass rises with $\sqrt{s_0}$ through the two hadron threshold without reaching a plateau. The positive parity projection, which gives nearly the same mass at the same $\sqrt{s_0}$, points in the same direction, since both masses follow the continuum threshold and not a resonance. Moderate changes of the acceptance levels also move the mass by an amount comparable to its distance from the two hadron threshold. To decide whether the channel binds, a condition on $\sqrt{s_0}$ is needed that does not come from the window alone.

In the $\rho$ meson and nucleon channels the MC sampling reproduces the published masses within their uncertainties. The gradient boosting classifier recovers the Borel windows of these channels well over the full grid but less accurately on the held out blocks, where the IoU is 0.66 for the $\rho$ meson and 0.85 for the nucleon. In the pentaquark channel the emulator selects the same continuum threshold as the direct calculation in 87\% of the held out samples, so that the direct MC remains the reference. Its main advantage is speed, since the trained emulator is about 140 times faster than the direct calculation with tabulated spectral densities. This makes the global sensitivity analysis, which identifies $m_c$ as the most influential input, and other designs with $10^4$ samples or more inexpensive. Used as a control variate, the emulator also reduces the variance of the MC mean by a factor of about eight. These gains concern the computation time and the sampling error only, and the uncertainty of the sum rule itself is unchanged.

\section*{Acknowledgements}
The authors thank the Scientific and Technological Research Council of Türkiye (TÜB\.{I}TAK) for support under Project No. 125F268.

\section{Appendix}

This appendix first gives the $\rho$ meson and nucleon sum rules on which the MC and ML procedure is benchmarked, and then the analytic $\Xi_b'\bar D$ spectral densities retained through $D\leq5$. In both parts we use the notation of the main text, in which $\langle\bar qq\rangle$, $\langle g_s^2G^2\rangle$ and $\langle\bar qg_s\sigma Gq\rangle=m_0^2\langle\bar qq\rangle$ are the condensates, $M_B^2$ is the Borel parameter and $s_0$ is the continuum threshold.

\subsection*{Benchmark sum rules for the \texorpdfstring{$\rho$}{rho} meson and nucleon}
The benchmark uses the sum rules of Ref.~\cite{Leinweber1997} for the currents
\begin{equation}
J_\mu^{\rho}=\tfrac{1}{2}\left(\bar u\gamma_\mu u-\bar d\gamma_\mu d\right),\qquad
J^{N}=\varepsilon^{abc}\Big[\big(u^{aT}C\gamma_5d^b\big)u^c+\beta\big(u^{aT}Cd^b\big)\gamma_5u^c\Big],
\end{equation}
where $\beta=-1$ gives the Ioffe current. Because the continuum is moved to the OPE side, $s_0$ enters through $E_n=1-e^{-x}\sum_{k=0}^{n}x^k/k!$ with $x=s_0/M_B^2$. The $\rho$ meson sum rule then reads
\begin{equation}
f_\rho^2\,e^{-M_\rho^2/M_B^2}
=\frac{1}{8\pi^2}\Big(1+\frac{\alpha_s}{\pi}\Big)M_B^2E_0
+\frac{1}{M_B^2}\Big[m_q\langle\bar qq\rangle+\frac{\langle g_s^2G^2\rangle}{96\pi^2}\Big]
-\frac{56\pi\alpha_s\kappa_\rho\langle\bar qq\rangle^2}{81\,M_B^4},
\label{eq:appendix-rho-sr}
\end{equation}
where $m_q\langle\bar qq\rangle=-m_\pi^2f_\pi^2/2$ with $f_\pi=93$ MeV and $\kappa_\rho$ measures the deviation of the four quark condensate from vacuum saturation. For the nucleon, the $\slashed q$ and unit structures give
\begin{align}
(2\pi)^4\lambda_N^2\,e^{-M_N^2/M_B^2}
={}&\frac{5+2\beta+5\beta^2}{64}\,L^{-4/9}\Big[M_B^6E_2+\frac{\langle g_s^2G^2\rangle}{4}M_B^2E_0\Big]
\notag\\
&+\frac{7-2\beta-5\beta^2}{24}\,(2\pi)^4\langle\bar qq\rangle^2L^{4/9}
-\frac{13-2\beta-11\beta^2}{96}\,\frac{(2\pi)^4m_0^2\langle\bar qq\rangle^2}{M_B^2}\,L^{-2/27},
\label{eq:appendix-nucleon-a}\\[1mm]
(2\pi)^2\lambda_N^2M_N\,e^{-M_N^2/M_B^2}
={}&-\langle\bar qq\rangle\Big[\frac{7-2\beta-5\beta^2}{16}\,M_B^4E_1
-\frac{3(1-\beta^2)}{16}\,m_0^2M_B^2L^{-14/27}E_0
\notag\\
&\hspace{20mm}+\frac{19+10\beta-29\beta^2}{1152}\,\langle g_s^2G^2\rangle\Big],
\label{eq:appendix-nucleon-b}
\end{align}
where $L=\ln(M_B/\Lambda_{\rm QCD})/\ln(0.5~{\rm GeV}/\Lambda_{\rm QCD})$ carries the leading logarithmic running, and the value 0.5 GeV in its denominator is a fixed parameter taken from that reference. The highest dimension terms entering the window criteria are the $\langle\bar qq\rangle^2/M_B^4$ term of Eq.~\eqref{eq:appendix-rho-sr}, the $m_0^2\langle\bar qq\rangle^2$ term of Eq.~\eqref{eq:appendix-nucleon-a} and the $\langle\bar qq\rangle\langle g_s^2G^2\rangle$ term of Eq.~\eqref{eq:appendix-nucleon-b}. The QCD inputs are the Gaussian distributions of Ref.~\cite{Leinweber1997}, namely $\langle\bar qq\rangle=-(1.32\pm0.13)\times10^{-2}$ GeV$^3$, $\langle g_s^2G^2\rangle=1.2\pm0.6$ GeV$^4$, $m_0^2=0.72\pm0.08$ GeV$^2$, $\kappa_\rho=6\pm2$, $\Lambda_{\rm QCD}=0.15\pm0.04$ GeV and $\alpha_s/\pi=0.117\pm0.012$, with $\kappa_\rho$ and $\Lambda_{\rm QCD}$ restricted to $[1,10]$ and $[0.10,0.20]$ GeV. As in that reference, the condensate that forms $\langle\bar qg_s\sigma Gq\rangle$ in the $m_0^2$ terms of Eqs.~\eqref{eq:appendix-nucleon-a} and \eqref{eq:appendix-nucleon-b} is held at its central value, so that only $m_0^2$ varies in the mixed condensate.

\subsection*{Spectral densities of the \texorpdfstring{$\Xi_b'\bar D$}{Xi_b' Dbar} channel}
The current, the correlation function, the parity projection, the Borel sum rule and the working criteria, which are defined in the Methodology section, are not repeated here. For the isoscalar current the correlator is the sum $D+X$ of the direct contractions $D$ and of the contractions $X$ in which the $u$ and $d$ quarks are exchanged between the two components of the current. Terms with a common simplex measure have been combined, and terms that differ only by the exchange of the two light quarks have been symmetrized. The densities that enter the sum rule are
\begin{equation}\rho_i(s)=\sum_{D=0,3,4,5}\rho_i^{(D)}(s),\qquad i=0,1.\end{equation}

For $N=4,5$ we define the simplex measure and the common kinematic quantities by
\begin{align}
\int d\Omega_N
&\equiv \int_0^1\!\prod_{i=1}^{N}dx_i\;
\delta\!\left(1-\sum_{i=1}^{N}x_i\right),
&
P_N&=\prod_{i=1}^{N}x_i,\\
U_N&=\sum_{i=1}^{N}\prod_{j\neq i}x_j,
&
r_N&=\frac{P_N}{U_N},\\
\bar m_N^2&=\frac{U_N}{P_N}\left(x_1m_c^2+x_Nm_b^2+x_{N-1}m_s^2\right),
&
\Delta_N&=s-\bar m_N^2.
\end{align}
Here $x_{N-1}$ belongs to the strange line. In the terms proportional to $\langle\bar ss\rangle$ and $\langle\bar sg_s\sigma Gs\rangle$ the strange line is replaced by the condensate, $x_{N-1}$ belongs to a light quark, and the $m_s^2$ term is absent from $\bar m_4^2$. The spectral cut is abbreviated as
\begin{equation}
\mathcal D_n^{(N)}(s)=\frac{(r_N\Delta_N)^n}{n!}\,\Theta(\Delta_N)\quad(n\geq0),\qquad \mathcal D_{-1}^{(N)}(s)=\delta(r_N\Delta_N).
\end{equation}
\subsubsection*{Dimension zero}
The two perturbative densities are
\begin{align}
\rho_1^{(0)}(s)
={}&\frac{48}{(4\pi)^8}\int d\Omega_5\,
\frac{r_5^2}{U_5^2P_5}
\Big\{
r_5s\big(m_cm_sx_1x_4+26r_5^2s\big)\mathcal D_3^{(5)}
\notag\\[-1mm]
&\hspace{31mm}
+\big(3m_cm_sx_1x_4+208r_5^2s\big)\mathcal D_4^{(5)}
+312r_5\mathcal D_5^{(5)}
\Big\},
\label{eq:appendix-rho10}
\\[1mm]
\rho_0^{(0)}(s)
={}&\frac{48m_b}{(4\pi)^8}\int d\Omega_5\,
\frac{r_5x_5}{U_5^2P_5}
\Big\{
r_5s\big(2m_cm_sx_1x_4+13r_5^2s\big)\mathcal D_3^{(5)}
\notag\\[-1mm]
&\hspace{31mm}
+2\big(2m_cm_sx_1x_4+39r_5^2s\big)\mathcal D_4^{(5)}
+78r_5\mathcal D_5^{(5)}
\Big\}.
\label{eq:appendix-rho00}
\end{align}

\subsubsection*{Dimension three}
With the combinations
\begin{equation}
q_1=2m_cx_1+m_sx_3,\qquad q_0=m_cx_1+2m_sx_3,
\label{eq:q1q0}
\end{equation}
which also enter at dimension five, the quark condensate terms are
\begin{align}
\rho_1^{(3)}(s)
={}&\frac{1}{(4\pi)^6}\int d\Omega_4\,\frac{r_4^2}{U_4^2P_4}
\Big\{
-56\langle\bar qq\rangle\,q_1
\Big[r_4s\mathcal D_2^{(4)}+3\mathcal D_3^{(4)}\Big]
\notag\\
&\hspace{8mm}
+4\langle\bar ss\rangle
\Big[13m_sr_4^3s^2\mathcal D_1^{(4)}
-r_4s\big(m_cx_1-104m_sr_4\big)\mathcal D_2^{(4)}
-3\big(m_cx_1-52m_sr_4\big)\mathcal D_3^{(4)}
\Big]
\Big\},
\label{eq:appendix-rho13}
\\[1mm]
\rho_0^{(3)}(s)
={}&\frac{m_b}{(4\pi)^6}\int d\Omega_4\,\frac{r_4x_4}{U_4^2P_4}
\Big\{
-56\langle\bar qq\rangle\,q_0
\Big[r_4s\mathcal D_2^{(4)}+2\mathcal D_3^{(4)}\Big]
\notag\\
&\hspace{8mm}
+2\langle\bar ss\rangle
\Big[13m_sr_4^3s^2\mathcal D_1^{(4)}
-2r_4s\big(2m_cx_1-39m_sr_4\big)\mathcal D_2^{(4)}
-2\big(4m_cx_1-39m_sr_4\big)\mathcal D_3^{(4)}
\Big]
\Big\}.
\label{eq:appendix-rho03}
\end{align}

\subsubsection*{Dimension four}
For the gluon condensate, we collect the remaining parameter dependence into the polynomials
\begin{align}
\Phi_1={}&28x_1x_2+28x_1x_3+x_1x_5+4x_2x_3+7x_2x_5+7x_3x_5+13x_4x_5,
\label{eq:phi1}
\\
\Psi_1={}&4x_1^3x_4+6x_1^2x_2x_4+6x_1^2x_3x_4-6x_1^2x_4^2+3x_1^2x_4x_5+6x_1x_2x_3x_4
\notag\\
&-3x_1x_2x_4^2+3x_1x_2x_4x_5-3x_1x_3x_4^2+3x_1x_3x_4x_5+3x_1x_4^2x_5,
\label{eq:psi1}
\\
\Phi_0={}&42x_1x_2+42x_1x_3-3x_1x_4+3x_1x_5+6x_2x_3-21x_2x_4+21x_2x_5
\notag\\
&-21x_3x_4+21x_3x_5+39x_4x_5+52x_5^2,
\label{eq:phi0}
\\
\Psi_0={}&8x_1^3x_4+12x_1^2x_2x_4+12x_1^2x_3x_4+12x_1x_2x_3x_4+3x_1x_2x_4x_5
\notag\\
&+3x_1x_3x_4x_5+6x_1x_4^2x_5+8x_1x_4x_5^2.
\label{eq:psi0}
\end{align}
The $\slashed q$ density is then
\begin{equation}
\rho_1^{(4)}(s)=
\frac{\langle g_s^2G^2\rangle}{(4\pi)^8}
\int d\Omega_5\,\frac{r_5^2}{U_5^2P_5}
\sum_{n=0}^{3}A_{1n}^{(4)}\mathcal D_n^{(5)},
\label{eq:appendix-rho14}
\end{equation}
with
\begin{align}
A_{10}^{(4)}={}&-\frac{2r_5s}{3}
\Big[
26r_5^2s\big(m_b^2x_5^3+m_c^2x_1^3\big)
+m_cm_sr_5^2sx_1^2x_4+m_b^2m_cm_sx_1x_4x_5^3
\Big],
\label{eq:A10}
\\
A_{11}^{(4)}={}&\frac{1}{3}
\Big[
3r_5^3s^2\Phi_1
-416r_5^2s\big(m_b^2x_5^3+m_c^2x_1^3\big)
-16m_cm_sr_5^2sx_1^2x_4
\notag\\
&\hspace{8mm}
+m_cm_sr_5s\Psi_1
-6m_b^2m_cm_sx_1x_4x_5^3
\Big],
\label{eq:A11}
\\
A_{12}^{(4)}={}&8r_5^2s\Phi_1
-208r_5\big(m_b^2x_5^3+m_c^2x_1^3\big)
-8m_cm_sr_5x_1^2x_4+m_cm_s\Psi_1,
\label{eq:A12}
\\
A_{13}^{(4)}={}&12r_5\Phi_1.
\label{eq:A13}\end{align}
For the scalar invariant we write
\begin{equation}\rho_0^{(4)}(s)=
\frac{\langle g_s^2G^2\rangle}{(4\pi)^8}
\int d\Omega_5\,\frac{m_br_5x_5}{U_5^2P_5}
\sum_{n=0}^{3}A_{0n}^{(4)}\mathcal D_n^{(5)},
\label{eq:appendix-rho04}\end{equation}
where
\begin{align}A_{00}^{(4)}={}&-\frac{2r_5^3s^2}{3}
\Big[
13r_5^2sx_5+13m_c^2x_1^3+2m_cm_sx_1x_4\big(x_1+x_5\big)
\Big],
\label{eq:A00}
\\
A_{01}^{(4)}={}&\frac{r_5s}{3}
\Big[
r_5^2s\Phi_0-312r_5^3sx_5-156m_c^2r_5x_1^3
-24m_cm_sr_5x_1x_4\big(x_1+x_5\big)+m_cm_s\Psi_0
\Big],
\label{eq:A01}
\\
A_{02}^{(4)}={}&\frac{2}{3}
\Big[
3r_5^2s\Phi_0-468r_5^3sx_5-78m_c^2r_5x_1^3
-12m_cm_sr_5x_1x_4\big(x_1+x_5\big)+m_cm_s\Psi_0
\Big],
\label{eq:A02}
\\
A_{03}^{(4)}={}&2r_5\big(\Phi_0-104r_5x_5\big).
\label{eq:A03}
\end{align}

\subsubsection*{Dimension five}
For the mixed condensates, define in addition to Eq.~\eqref{eq:q1q0}
\begin{align}
B_1={}&56m_cx_1^2+4m_cx_1x_2+m_cx_1x_4+2m_sx_1x_3+2m_sx_2x_3+7m_sx_3x_4,
\notag\\
B_0={}&28m_cx_1^2+2m_cx_1x_2-m_cx_1x_3+m_cx_1x_4+4m_sx_1x_3+4m_sx_2x_3+14m_sx_3x_4,
\notag\\
C_1={}&2x_1^2+x_1x_2+x_1x_3-x_1x_4,
\notag\\
C_0={}&x_1+7x_2+7x_3-13x_4.
\label{eq:D5compact}
\end{align}
The $\slashed q$ contribution is
\begin{align}
\rho_1^{(5)}(s)
={}&\frac{1}{(4\pi)^6}\int d\Omega_4\,\frac{r_4^2}{U_4^2P_4}
\Bigg\{
\langle\bar qg_s\sigma Gq\rangle
\Big[14r_4^3s^2q_1\mathcal D_0^{(4)}
+r_4s\big(112r_4q_1-B_1\big)\mathcal D_1^{(4)}
\notag\\
&\hspace{8mm}
+3\big(56r_4q_1-B_1\big)\mathcal D_2^{(4)}\Big]
+\langle\bar sg_s\sigma Gs\rangle
\Big[-\frac{26}{3}m_sr_4^5s^3\mathcal D_{-1}^{(4)}
\notag\\
&\hspace{8mm}
+\frac{r_4^3s^2}{2}\big(2m_cx_1-260m_sr_4+13m_sx_4\big)\mathcal D_0^{(4)}
\notag\\
&\hspace{8mm}
+\frac{r_4s}{2}\big(16m_cr_4x_1-1040m_sr_4^2+104m_sr_4x_4+m_cC_1\big)\mathcal D_1^{(4)}
\notag\\
&\hspace{8mm}
+\frac{1}{2}\big(24m_cr_4x_1-1040m_sr_4^2+156m_sr_4x_4+3m_cC_1\big)\mathcal D_2^{(4)}\Big]
\Bigg\}.
\label{eq:appendix-rho15}
\end{align}
The scalar contribution is
\begin{align}
\rho_0^{(5)}(s)
={}&\frac{m_b}{(4\pi)^6}\int d\Omega_4\,\frac{r_4x_4}{U_4^2P_4}
\Bigg\{
\langle\bar qg_s\sigma Gq\rangle
\Big[14r_4^3s^2q_0\mathcal D_0^{(4)}
+r_4s\big(84r_4q_0-B_0\big)\mathcal D_1^{(4)}
\notag\\
&\hspace{8mm}
+2\big(42r_4q_0-B_0\big)\mathcal D_2^{(4)}\Big]
+\langle\bar sg_s\sigma Gs\rangle
\Big[-\frac{13}{3}m_sr_4^5s^3\mathcal D_{-1}^{(4)}
\notag\\
&\hspace{8mm}
+\frac{r_4^3s^2}{2}\big(4m_cx_1-104m_sr_4-m_sC_0\big)\mathcal D_0^{(4)}
\notag\\
&\hspace{8mm}
+r_4s\big(12m_cr_4x_1-156m_sr_4^2-3m_sr_4C_0-m_cx_1x_4\big)\mathcal D_1^{(4)}
\notag\\
&\hspace{8mm}
+\big(12m_cr_4x_1-104m_sr_4^2-3m_sr_4C_0-2m_cx_1x_4\big)\mathcal D_2^{(4)}\Big]
\Bigg\}.
\label{eq:appendix-rho05}
\end{align}

These expressions retain the full dependence on $m_b$ and $m_c$, the linear $m_s$ terms of the numerators, including those from Eq.~\eqref{eq:mixed-ms}, $m_s^2$ in the strange denominators, and the dependence on the nonstrange and strange condensates.

\bibliographystyle{unsrt}
\bibliography{references}
\end{document}